\documentclass[12pt]{article}
\usepackage{enumerate}
\usepackage{graphicx}
\RequirePackage{natbib}
\usepackage{smile}
\usepackage{amsmath}
\usepackage{amsthm}
\usepackage{amssymb}

\usepackage{algorithm}
\usepackage{setspace}
\usepackage{soul}
\usepackage{color}
\usepackage[left=2.54cm,top=2.54cm,right=2.54cm,bottom=2.54cm]{geometry}
\usepackage[usenames,dvipsnames,svgnames,table]{xcolor}
\usepackage[colorlinks,
linkcolor=black,
citecolor=black
]{hyperref}
\usepackage{fullpage}
\renewcommand{\baselinestretch}{1.72}
\usepackage{algorithmic}
\usepackage{algorithm}
\usepackage{appendix}
\usepackage{caption}
\usepackage{multirow}
\usepackage{booktabs}
\usepackage[T1]{fontenc}
\usepackage{xr}
\usepackage{makecell}
\usepackage{textcomp}
\usepackage{tabularx,ragged2e,booktabs,caption}
\newcolumntype{C}[1]{>{\Centering}m{#1}}

\newcolumntype{P}[1]{>{\centering\arraybackslash}p{#1}}
\usepackage{arydshln}
\usepackage{comment}
\newcommand{\zetanqp}{\zeta_{n,q,p}}

\usepackage{geometry}
\usepackage{float}
\usepackage{booktabs}
\usepackage{siunitx}
\makeatletter
\newcommand*{\addFileDependency}[1]{
  \typeout{(#1)}
  \@addtofilelist{#1}
  \IfFileExists{#1}{}{\typeout{No file #1.}}
}
\makeatother

\newcommand*{\myexternaldocument}[1]{%
    \externaldocument{#1}%
    \addFileDependency{#1.tex}%
    \addFileDependency{#1.aux}%
}
\myexternaldocument{supp}

\title{Multi-Source Mixed-Type Data Integration via Covariate-Adjusted Generalized Factor Models}
\date{}

\author{
Jing Ouyang$^1$, Chengyu Cui$^2$, Weijing Tang$^3$\\~\\
\small 1. Faculty of Business and Economics, University of Hong Kong\\
\small 2. Department of Statistics, University of Michigan\\
\small 3. Department of Statistics \& Data Science, Carnegie Mellon University
}

\begin{document}
\pagenumbering{arabic}

\def\spacingset#1{\renewcommand{\baselinestretch}%
{#1}\small\normalsize} \spacingset{1}

\maketitle

 \spacingset{1.75} 

\begin{abstract}
Covariate-adjusted latent factor models are widely used to capture unobserved factors and evaluate the effects of observed covariates on high-dimensional responses. In many applications, however, response data are often collected from multiple sources, where subjects are distinct across sources, only partially overlapping sets of measurements are observed, and the responses may be heterogeneous, including continuous, discrete, and mixed-type. 
A key challenge in integrating such data is that model parameters estimated separately from different sources are generally expressed under different parameterizations. To address this challenge, we develop an estimate-then-align procedure that leverages shared measurements to integrate source-specific estimators under covariate-adjusted generalized factor models. We establish estimation consistency and asymptotic normality for the integrated estimators. The performance of the proposed method is illustrated through numerical studies and applications to single-cell multi-omics data.


\end{abstract}

\section{Introduction}







\begin{figure}[htbp]
    \centering
    \includegraphics[width=0.46\linewidth]{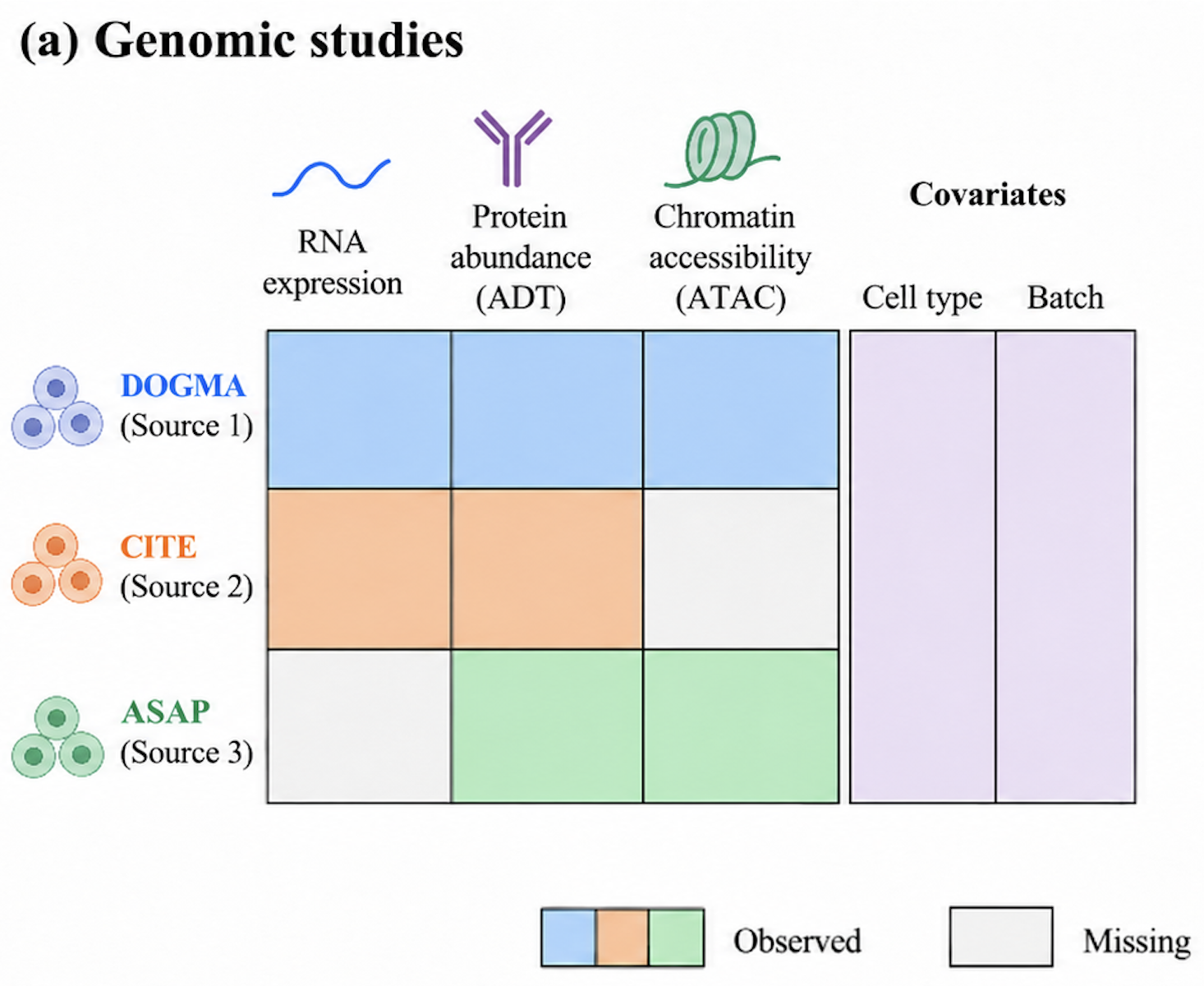}~ \includegraphics[width=0.46\linewidth]{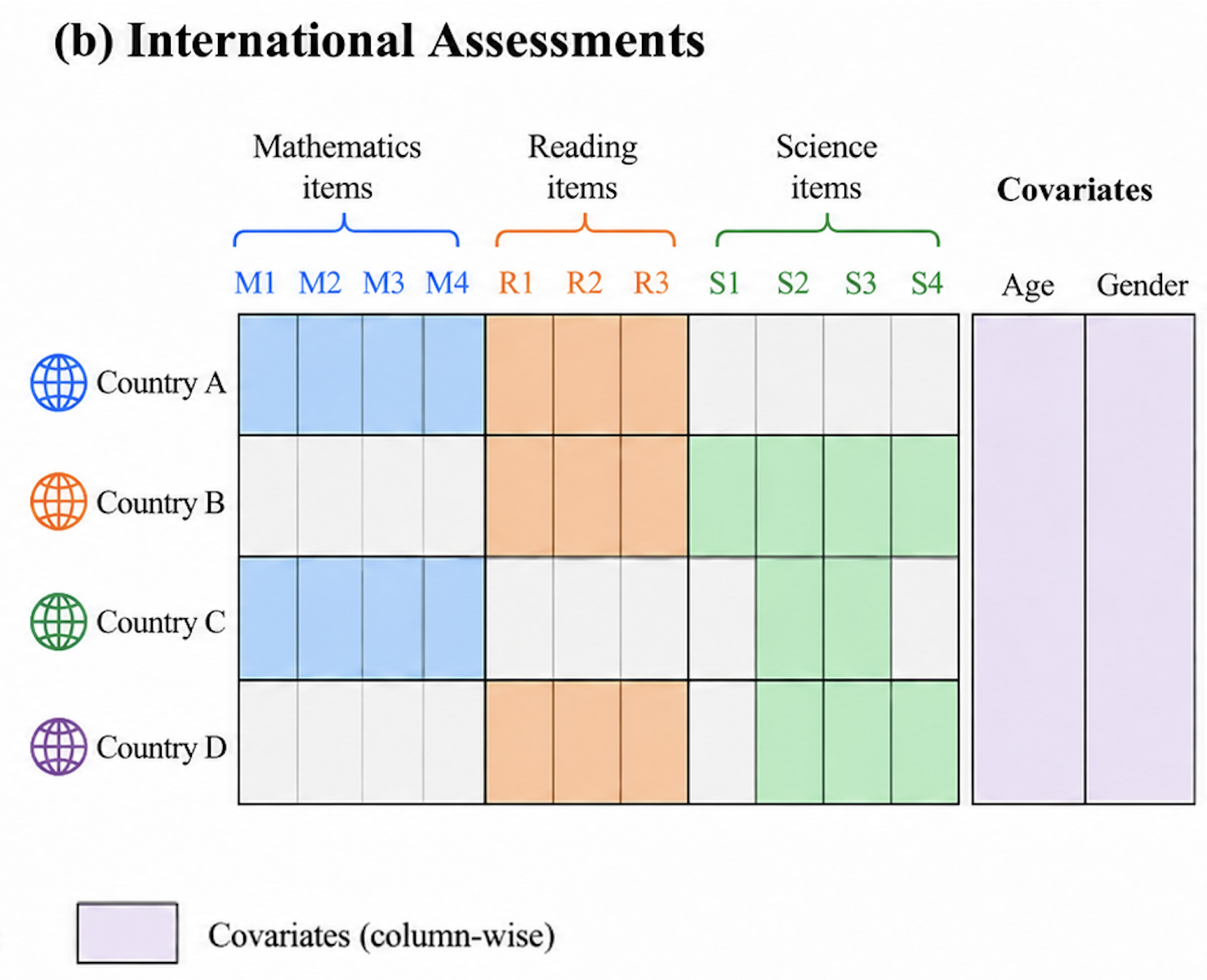}
    \caption{
    Block-wise incomplete data from multiple sources, each with a distinct set of subjects, with (a) single-cell multi-omics assays; (b) international large-scale assessments. Colored blocks are observed, where gray blocks are missing, and purple blocks indicate observed for all subjects.
 }
    \label{fig:obs intro}
\end{figure}

Latent factor models provide a useful framework for inferring unobserved variables from observed responses and have been extensively studied in the statistics, econometrics, and psychometrics literature~\citep{bai2003inferential,andersonintroduction,bartholomew2011latent}. Building on this, covariate-adjusted latent factor models further incorporate observed covariates to examine their effects on the responses while accounting for unobserved latent factors. 
The latent factors, in turn, capture variation and dependence among responses that are not explained by the observed covariates. These models have attracted considerable recent attention~\citep{guo2021doubly,fan2022latent,lee2025ghive,ouyang2024statistical}. However, existing work has mainly focused on responses collected from a single source. In many modern applications, data are increasingly available from multiple sources. Integrating these data can facilitate comparisons of individuals on a common latent scale and improve estimation and inference by pooling information across sources.
Integration of data from multiple sources requires accounting for two common features of real-world data.
First, different sources often contain distinct sets of individuals and collect overlapping but non-identical sets of measurements. This gives rise to a block-wise incomplete observation pattern, as measurements not collected by a given source are unobserved for all individuals from that source, resulting in entire blocks of missing entries.
Second, the responses observed from multiple sources are often heterogeneous in data type and, depending on the measurement, may be binary, count, continuous, or mixed-type.
Such structures arise in a wide range of applications, including educational assessments~\citep{chen2023statistical}, genomic studies~\citep{tseng2015integrating}, and healthcare research~\citep{zheng2025chain}.
For example,
\begin{itemize}
   


    \item  In genomic studies, data are often collected across different sites or experimental platforms, with distinct cells observed in each source and overlapping but non-identical sets of molecular measurements. For example, single-cell studies may collect different combinations of RNA expression, protein abundance, and chromatin accessibility across sources. These measurements may also differ in type, such as count-valued RNA and protein measurements and binary indicators of chromatin accessibility, resulting in block-wise incomplete and mixed-type responses; see Figure~\ref{fig:obs intro}(a).

    \item  In International Large-Scale Assessments (ILSAs), data are collected across different countries or regions, with distinct students participating in each source and partially overlapping sets of administered test items~\citep{oecd2020}. Assessment items may also generate heterogeneous response types, such as binary and ordinal responses. This similarly leads to block-wise incomplete and potentially mixed-type response data across sources, as in the example shown in Figure~\ref{fig:obs intro}(b).


\end{itemize}

Block-wise missingness induced by source-specific measurement sets has attracted increasing attention, extending beyond conventional settings with uniformly random missingness.
This structured missingness has motivated a growing literature on structured matrix completion and multi-source matrix integration~\citep{cai2016structured,zhou2023multi,zheng2025chain}, regression, prediction, and model selection~\citep{yu2020optimal,zhang2020imputed,xue2021integrating}. 
More closely related to our setting, recent studies have investigated latent factor and low-rank models under block-wise incomplete observations. For instance, \citet{xiong2023large} and \citet{su2025inference} studied large-dimensional factor models under general missingness patterns, including block-wise and staggered missingness arising in panel data. \citet{choi2024matrix} considered low-rank matrix completion under nonrandom block-wise and staggered missingness, particularly in panel settings where a subset of units is observed over all periods and all units are observed over a common set of pre-treatment periods. More recently, \citet{zheng2025chain} and \citet{zheng2026cluster} studied chain-linked block-wise structures, where different observed submatrices need not share a common overlap but can be connected through a sequence of pairwise overlaps, allowing information to be propagated across blocks. \citet{liu2026representation} further considered unified representation learning when block-wise missingness co-occurs with block-wise signal heterogeneity. 


Different sources often collect different types of measurements, calling for modeling approaches for heterogeneity in multi-source data integration beyond linear models. However, existing work on multi-source factor modeling has mainly focused on linear models~\citep{xiong2023large, su2025inference, zheng2025chain}, which are not directly suited to discrete or mixed-type responses.  
In addition, existing methods have largely focused on latent factor or low-rank models without covariate adjustment.
In many scientific applications, however, the effects of observed covariates after accounting for latent factors are themselves of primary interest.
These motivate the development of covariate-adjusted generalized factor models that accommodate heterogeneous response types and enable joint estimation and inference for covariate effects and latent factors under block-wise incomplete observations.



Under the block-wise pattern, we consider estimating the model separately within each source and then integrating the resulting estimates.
A primary challenge of estimation is cross-source alignment. Fitting the model separately within each source may yield estimates under different parameterizations, preventing direct comparison or integration. This problem is particularly hard under the covariate-adjusted generalized factor model. Specifically,
for standard factor models without covariates, latent factors and loadings are identifiable only up to rotational transformations. 
Incorporating covariates introduces an additional shift indeterminacy, as covariate-related variation can be absorbed into the latent factors, with corresponding adjustments to the covariate effects, without changing the response distribution. 
Although both indeterminacies also arise in single-source models, separate estimation within each source may yield different parameterizations.
Therefore, integrating source-specific estimates requires carefully aligning the latent factors, loadings, and covariate effects under a common parameterization.

To address this challenge, we develop an \emph{estimate-then-align} framework under covariate-adjusted generalized factor models for mixed-type responses. 
We first use shared measurements to estimate the transformations relating source-specific loading estimates and align them to a common parameterization.
Given the aligned loadings, we then estimate the remaining source-specific shifts and use them to align and integrate the covariate effects and latent factors.
Finally, we normalize the integrated estimates to satisfy the global identifiability conditions.
This ordering is motivated by the fact that the shifts in covariate effects depend on the loading parameters, which must first be aligned across sources.



Theoretically, we establish estimation consistency and asymptotic normality for the aligned factor loadings, covariate effects, and latent factors, enabling uncertainty quantification for the integrated parameters under block-wise incomplete observations. 
A key theoretical challenge arises from the dependence among 
the aligned estimators induced by our sequential alignment 
and averaging procedure, which gives rise to a more complex dependence structure than that of existing chain-linked approaches.
Specifically, because previously aligned estimators are reused in subsequent alignment steps, estimation errors from the same source can propagate through multiple steps, which complicates inference.
Our theoretical analysis addresses this challenge and characterizes how the convergence
rates depend on the sizes of individual sources and their overlaps. Furthermore, our results remain valid even when the proportion of shared items vanishes, thereby accommodating more general block-wise missingness patterns than the proportional-overlap settings considered in related work~\citep{xiong2023large,su2025inference}.
The aligned latent factors allow subjects from different sources to be compared on a common scale and can be further used in downstream analyses such as clustering, group comparisons, and factor-based regression. The inference results for covariate effects also support feature-level and group-wise testing after adjusting for latent factors.




The rest of the paper is organized as follows. Section~\ref{sec:model} introduces the covariate-adjusted generalized factor model and the multi-source block-wise observation pattern. Section~\ref{sec:estimation} presents the proposed estimate-then-align estimation method.
Section~\ref{sec:theory} establishes the consistency and the asymptotic normality of the aligned estimators. Section~\ref{sec:simulation} evaluates the finite-sample performance of the proposed method through simulation studies, and Section~\ref{sec:real data} provides a real-data application to single-cell multi-omics data. 

{\noindent \em Notation:} 
For any positive integer $N$, let $[N] = \{1, \dots, N\}$. For a matrix $\Ab = (a_{ij})_{n\times l}$, define
$\|\Ab\|_{\infty,1}=\max_{j\in[l]}\sum_{i=1}^{n}|a_{ij}|$
and
$\|\Ab\|_{1,\infty}=\max_{i\in[n]}\sum_{j=1}^{l}|a_{ij}|$
as the maximum absolute column sum and maximum absolute row sum, respectively.
For a symmetric matrix $\Ab$, let $\lambda_{\min}(\Ab)$ and $\lambda_{\max}(\Ab)$ denote the smallest and largest eigenvalues, respectively.
Let $\| \Ab\|_{\max} = \max_{i,j} |a_{ij}|$ denote the maximum absolute entry, $\|\Ab\|_F=(\sum_{i=1}^{n}\sum_{j=1}^{l}|a_{ij}|^2)^{1/2}$ the Frobenius norm, and
$\|\Ab\|_{2,\infty}=\max_{i\in[n]}(\sum_{j=1}^l|a_{ij}|^2)^{1/2}$ the row-wise $\ell_2$ norm.
Let $\| \cdot \|_{\varphi_1}$ be the sub-exponential norm. 

\section{Model Setup}	
\label{sec:model}

Consider $n$ subjects from $L$ non-overlapping sources with a total of $q$ possible measurements. Let $\bX_i \in \RR^p$ denote the observed covariate vector for subject $i$, and let $\bU_i \in \RR^K$ denote the corresponding latent variable, where $K$ is assumed known and fixed. 
For each subject $i \in [n]$ and item $j \in [q]$, let $y_{ij}$ denote the response variable associated with subject $i$ and item $j$, and assume that
\begin{equation}
y_{ij} \sim p_{ij}(\cdot \mid w_{ij}),
\qquad
w_{ij} = \bgamma_j^{\T}\bU_i + \bbeta_j^{\T}\bX_i,
\label{eq model}
\end{equation}
where $\bbeta_j \in \RR^p$ is the item-specific coefficient vector for the observed covariates, and $\bgamma_j \in \RR^K$ is the loading vector. Conditional on $\{w_{ij}\}_{i\in[n],j\in[q]}$, the responses are assumed to be independent. Here, the $p_{ij}(\cdot \mid w_{ij})$ is a known probability density or mass function, which can vary across subjects and items, thereby accommodating a broad class of response types, including binary, count, and other mixed-type outcomes.
For notational convenience, we use $\bphi = (\Bb, \bGamma, \Ub)$ to denote the collection of all parameters throughout the manuscript, where $\Bb = (\bbeta_1, \dots, \bbeta_q)^{\intercal}\in \RR^{q \times p}$ is the collection of covariate effects across all items, $\bGamma = (\bgamma_1, \dots, \bgamma_q)^{\intercal}\in \RR^{q\times K}$ aggregates loading vectors for all items and $\Ub = (\bU_1, \dots, \bU_n)^{\intercal}\in \RR^{n \times K}$ aggregates latent variables for all subjects.




Model~\eqref{eq model} describes how observed covariates and latent factors affect the responses and has a wide range of scientific applications.
In single-cell multi-omics studies, for example, $y_{ij}$ is the measurement of molecular feature $j$ in cell $i$, $\bX_i$ may include characteristics like cell type, and $\bU_i$ captures latent biological variation not explained by observed covariates.
In practice, such studies are often conducted across experimental platforms that measure distinct sets of cells and overlapping but non-identical sets of molecular features.
Consequently, each source provides responses for only a subset of the $q$ measurements, yielding a block-wise incomplete response matrix. 

\begin{figure}[h!]
    \centering
    \includegraphics[width=0.7\linewidth]{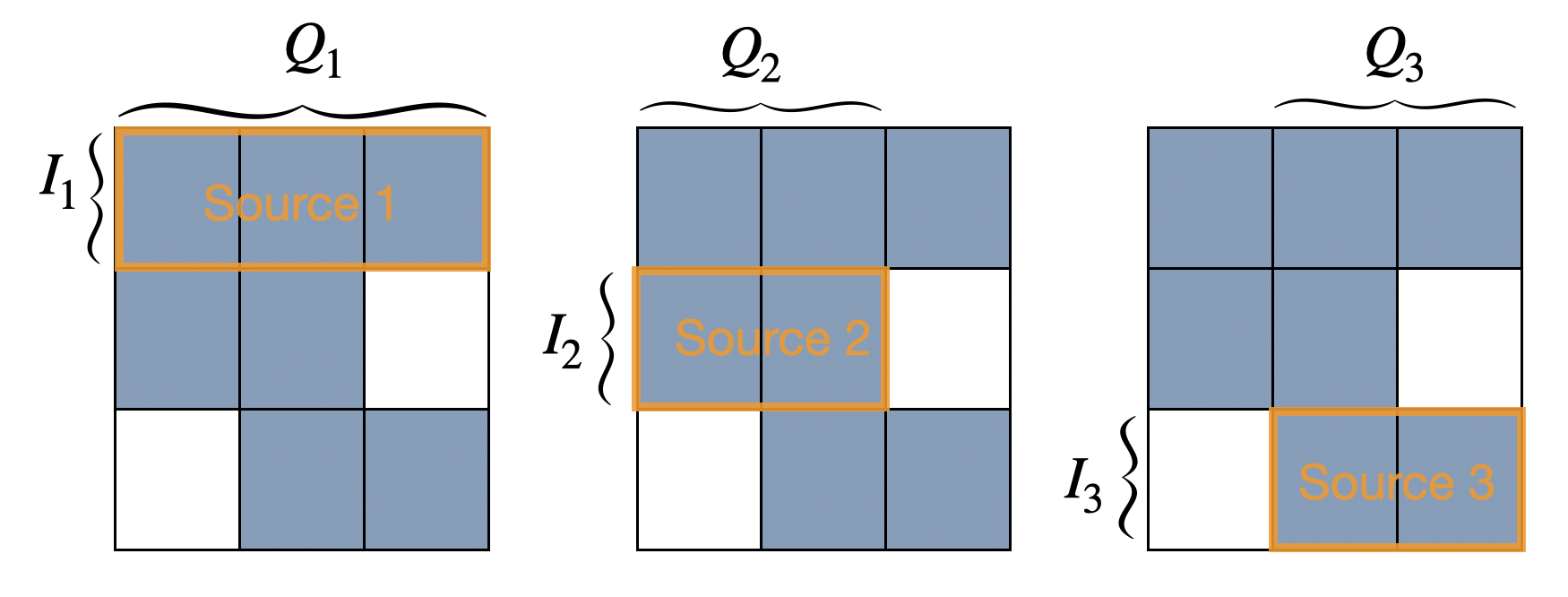}
    \caption{Block-wise observation pattern with three sources. Shaded cells are observed; the highlighted block in each panel marks the subjects $\mathcal{I}_s$ and measurements $\mathcal{Q}_s$ of source $s$.}
    \label{fig:block illustration}
\end{figure}

To formalize this observation pattern, let $\cI_s \subseteq [n]$ denote the set of subjects in source $s$, where the subject sets are mutually exclusive and collectively exhaustive, that is, $\cup_{s\in[L]} \cI_s = [n]$ and $\cI_s \cap \cI_{s'} = \varnothing$ for any $s \neq s'$. 
 Subjects in source $s$ are assigned a subset of measurements indexed by $\cQ_s \subseteq [q]$ with $\cup_{s\in[L]} \cQ_s = [q]$. Denote $|\cI_s| = n_s$ and $|\cQ_s| = q_s$. Because all subjects within a source are observed on a subset of measurements, each source contributes a block of observed responses in the response matrix. Since the measurement subsets differ across sources, different sources observe different subsets of columns, resulting in a block-wise incomplete response matrix. See Figure~\ref{fig:block illustration} for an illustration.
Under this observation pattern, model~\eqref{eq model} is defined for every subject $i\in[n]$ and measurement $j\in[q]$, whereas only the responses specified by the source-specific measurement sets are observed. In particular, for a subject $i\in\cI_s$, $y_{ij}$ is observed if $j\in\cQ_s$ and is unobserved otherwise.











To conduct estimation and inference, we first introduce identifiability constraints to resolve the intrinsic indeterminacies of the model, which arise even when all responses are observed.
The parameters in~\eqref{eq model} are subject to two global
identifiability issues.  The first
is the rotation indeterminacy: the latent variables
$\bU_i$ and loading parameters $\bgamma_j$ can be simultaneously transformed
by an invertible matrix without changing the distribution of the observed
responses~\citep{bai2003inferential}.  To address this rotation indeterminacy, we impose $n^{-1}\Ub^\T\Ub= \Ib_K$ and require $q^{-1}\bGamma^\T\bGamma$ to be diagonal with distinct diagonal entries in decreasing order. 
The second is shift indeterminacy: without further restrictions, part of the effect of the observed covariates on the responses may instead be represented through the latent variables, making the covariate effects $\bbeta_j$ not separately identifiable from the latent component $\bgamma_j^{\T}\bU_i$.
Following the literature on covariate-adjusted factor models in the single-source setting~\citep{leek2008general, wang2017confounder, bing2023inference}, we remove the shift indeterminacy by imposing
$\cP_{\Gamma}\Bb=\zero$, where
$\cP_{\Gamma}=\bGamma(\bGamma^\T\bGamma)^{-1}\bGamma^\T$ is the projection matrix onto the column space of $\bGamma$. This condition is equivalent to $\bGamma^\T\Bb=\zero$, requiring the covariate effects to be orthogonal to the loading space, thereby separating the covariate component from the latent component. 

\section{Estimation Method}
\label{sec:estimation}

Motivated by the block-wise observation pattern, we develop an estimate-then-align strategy for integrating information across sources.
Specifically, we first estimate the model parameters locally within each source and then integrate the local estimators across sources. Such integration is nontrivial because the estimators obtained from different sources are generally expressed under different source-specific parameterizations. For clarity, we first explain the difficulty in cross-source alignment,
which motivates the estimation procedure developed subsequently.

Let $\bphi = (\Bb, \bGamma, \Ub)$ denote the collection of all parameters. For each source $s\in[L]$, let $\Bb_{\cQ_s}$ and $\bGamma_{\cQ_s}$ denote the submatrices of $\Bb$ and $\bGamma$ consisting of rows indexed by $\cQ_s$, and let $\Ub_{\cI_s}$ and $\Xb_{\cI_s}$ denote the submatrices of $\Ub$ and $\Xb$ consisting of rows indexed by $\cI_s$.
We denote the source-specific parameters by
$\bphi^{(s)}
=
(\Bb^{(s)},\bGamma^{(s)},\Ub^{(s)})
=
(\Bb_{\cQ_s},\bGamma_{\cQ_s},\Ub_{\cI_s})$,
and write $\Xb^{(s)}=\Xb_{\cI_s}$ for the corresponding covariate matrix.
Writing $\ell_{ij}(w)=\log p_{ij}(y_{ij}\mid w)$ for the individual log-likelihood, the joint log-likelihood based on source $s$ involves only subjects $\cI_s$ and items $\cQ_s$:
\begin{equation}
\mathcal{L}_s(\bphi^{(s)})
=
\sum_{i\in\cI_s}\sum_{j\in\cQ_s}
\ell_{ij}(w_{ij}) = \sum_{i \in \cI_s} \sum_{j \in \cQ_s}  \ell_{ij}\big(\bgamma_j^\T \bU_i + \bbeta_j^\T \bX_i\big).
\label{eq:source likelihood}
\end{equation}

Importantly, when the model is fitted separately within each source, the global identifiability conditions introduced in Section~\ref{sec:model} do not ensure that the resulting source-specific estimators are expressed under a common parameterization.
Each local model has its own rotation and shift indeterminacies, and
the corresponding transformations may differ across sources.
This gives rise to a cross-source alignment issue.
Specifically, for source $s$, let $\Gb^{(s)} \in \RR^{K\times K}$ be any invertible
matrix and $\Ab^{(s)}\in \RR^{K\times p}$ be any matrix.
The source-specific parameters
$(\Bb^{(s)},\bGamma^{(s)},\Ub^{(s)})$
and the transformed parameters
\begin{equation}
(
\Bb^{(s)}+\bGamma^{(s)}\Ab^{(s)},\quad
\bGamma^{(s)}\{\Gb^{(s)}\}^{-\top},\quad
\{\Ub^{(s)}-\Xb^{(s)}(\Ab^{(s)})^\top\}\Gb^{(s)})
\label{eq:alignment issue}
\end{equation}
induce the same distribution for $\{Y_{ij}\}_{i\in\cI_s,j\in\cQ_s}$, and hence yield the same value of the source-specific likelihood $\cL_s(\cdot)$.
Another source $s'$ may analogously correspond to another pair
$(\Gb^{(s')},\Ab^{(s')})$, which can differ from $(\Gb^{(s)},\Ab^{(s)})$.
As a result, even for items shared by sources $s$ and $s'$,
the same loading and covariate-effect parameters may be
represented differently in the separately fitted models, which necessitates cross-source alignment before integration.

We next describe the estimation procedure, beginning with
the initial source-specific estimation.

\noindent {\bf Initial Source-Specific Estimation.} 
For each source $s\in[L]$, we estimate the source-specific parameters $\bphi^{(s)}$ by optimizing the log-likelihood of that source alone, subject to a set of working identifiability constraints:
\begin{align}
        (\hat{\bGamma}^{(s)}, \hat{\Ub}^{(s)}, \hat{\Bb}^{(s)}) 
        &= \argmin_{\bphi^{(s)}}  
        - \mathcal{L}_s(\bphi^{(s)}),\nonumber \\
        s.t. ~&  (\bGamma^{(s)})^{\T}\Bb^{(s)} = \zero; \;  n_s^{-1}(\Ub^{(s)})^\T\Ub^{(s)}= \Ib_K; \; \text{ and }q_s^{-1}(\bGamma^{(s)})^\T\bGamma^{(s)} = \text{diagonal}.\label{eq:initial source specific}
    \end{align}
The constraints in~\eqref{eq:initial source specific} address the rotation and shift indeterminacies within each source and provide a working parameterization for subsequent alignment.
They are imposed mainly for theoretical convenience and can be replaced by other valid sets of identifiability constraints.
The local source-specific estimators are subsequently
aligned to a common parameterization for integration.

\noindent {\bf Alignment on Loading Parameters.} 
We begin by aligning the source-specific loading estimators.
The alignment relies on the fact that each shared item across sources has the same loading vector.
Source-specific loading matrices may differ by certain linear transformations as shown in~\eqref{eq:alignment issue}, and we will estimate these transformations by solving least-squares problems using the loading estimates for shared items.

\begin{remark}
\em 
The alignment order is motivated by the transformation structure in the cross-source alignment challenge~\eqref{eq:alignment issue}.
 Across sources, the loading parameters $\bGamma^{(s)}$ differ only through the invertible transformation $\Gb^{(s)}$, whereas the covariate effects $\Bb^{(s)}$ are additionally affected by
shifts involving $\Ab^{(s)}$ and the loading parameters. 
The latent factors $\Ub^{(s)}$ are affected by both transformations $\Gb^{(s)}$ and $\Ab^{(s)}$. 
This makes alignment based on the loading matrix more natural and convenient, since it only requires estimating the invertible transformation $\Gb^{(s)}$. 
In an extended setting where sources share not only items but also subjects, aligning the estimators $\Ub^{(s)}$ is also an alternative. However, this approach is less convenient, since the latent factors are affected by both the shift $\Ab^{(s)}$ and invertible transformation $\Gb^{(s)}$. 
\end{remark}

Let $\tilde{\bGamma}^{(s)}$ denote the estimator obtained by aligning the source-specific loading estimator $\hat{\bGamma}^{(s)}$.
We next describe the construction of these aligned estimators.
We consider a pre-specified ordering of the sources such that each subsequent source shares a sufficient number of informative items with the previously aligned sources.
To start with, denote $\mathcal{C}_s=\{\tilde{\bGamma}^{(m)}:1\le m\le s\}$
as the collection of aligned loading estimators from the first $s$ sources.
Take the source $1$ as the reference and initialize
$\tilde{\bGamma}^{(1)}=\hat{\bGamma}^{(1)}$
and $\mathcal{C}_1=\{\tilde{\bGamma}^{(1)}\}$.

For each source $s=2,\ldots,L$, let
$\cO_s=(\cQ_1\cup\cdots\cup\cQ_{s-1})\cap\cQ_s$
denote the items shared with the previously aligned sources.
For each item $j\in\cO_s$, we average its available aligned loading estimates as
$\hat{\bgamma}_j^{\dagger,(s-1)}
=
{|\{m<s:j\in\cQ_m\}|}^{-1}
\sum_{m<s:\,j\in\cQ_m}\tilde{\bgamma}_j^{(m)}$.
The reference matrix $\hat{\bGamma}_{\cO_s}^{\dagger}$
has rows $(\hat{\bgamma}_j^{\dagger,(s-1)})^{\T}$,
ordered as in $\hat{\bGamma}^{(s)}_{\cO_s}$.
We estimate the transformation matrix by solving the following least-squares problem:
\[
\hat{\Wb}^{(s-1,s)}
=
\argmin_{\Gb\in\RR^{K\times K}}
\big\|
\hat{\bGamma}^{(s)}_{\cO_s}\Gb
-
\hat{\bGamma}_{\cO_s}^{\dagger}
\big\|_F.
\]
We then align the source-specific estimators and update the collection:
\[
\tilde{\bGamma}^{(s)}
=
\hat{\bGamma}^{(s)}\hat{\Wb}^{(s-1,s)},
\qquad 
\tilde{\Ub}^{(s)}
=
\hat{\Ub}^{(s)}(\hat{\Wb}^{(s-1,s)})^{-\T},
\qquad
\mathcal{C}_s
=
\mathcal{C}_{s-1}\cup\{\tilde{\bGamma}^{(s)}\}.
\]
After all sources have been aligned, we average the available estimates for each item in $\mathcal{C}_L$ to obtain the integrated loading estimator $\hat{\bGamma}^{\dagger}$, with rows $(\hat{\bgamma}_j^{\dagger})^\T$.





\noindent {\bf Alignment on Covariate Effects and Latent Factors.}
After aligning the loading matrices, we proceed to align the
covariate effects and latent factors.
As shown in~\eqref{eq:alignment issue}, the covariate effects
may still differ across sources due to source-specific shifts
involving $\Ab^{(s)}$.
Since items shared across sources should have the same covariate-effect parameters, we again rely on these shared items and use the estimates of covariate effects and loading estimators to
determine these shifts.
Specifically, we consider adjusted estimators of the form
$\hat{\Bb}^{(s)}+\tilde{\bGamma}^{(s)}\Ab$
and estimate the shift matrix by least squares on shared items.

Let $\bar{\Bb}^{(s)}$ denote the estimator obtained by aligning $\hat{\Bb}^{(s)}$, and let
$\mathcal{B}_s=\{\bar{\Bb}^{(m)}:1\le m\le s\}$
collect the aligned covariate-effect estimators from the first $s$ sources.
We use source $1$ as the reference and initialize
$\bar{\Bb}^{(1)}=\hat{\Bb}^{(1)}$ and
$\mathcal{B}_1=\{\bar{\Bb}^{(1)}\}$.
For each source $s=2,\ldots,L$, recall that $\cO_s$ contains the items shared with the previously aligned sources.
Using the estimates in $\mathcal{B}_{s-1}$, we define the reference vector for each shared item $j\in\cO_s$ as
$\hat{\bbeta}_j^{\dagger,(s-1)}
=
{|\{m<s:j\in\cQ_m\}|}^{-1}
\sum_{m<s:\,j\in\cQ_m}\bar{\bbeta}_j^{(m)}$.
The reference matrix $\hat{\Bb}_{\cO_s}^{\dagger}$
has rows $(\hat{\bbeta}_j^{\dagger,(s-1)})^{\T}$,
ordered as in $\hat{\Bb}^{(s)}_{\cO_s}$.

We estimate the shift matrix by solving the following least-squares problem:
\[
\widehat{\Ab}^{(s)}
=
\argmin_{\Ab\in\RR^{K\times p}}
\big\|
\hat{\Bb}_{\cO_s}^{(s)}
+
\tilde{\bGamma}_{\cO_s}^{(s)}\Ab
-
\hat{\Bb}_{\cO_s}^{\dagger,(s-1)}
\big\|_F^2.
\]
We then update the source-specific covariate-effect and
latent factor estimators as
\[
\bar{\Bb}^{(s)}
=
\hat{\Bb}^{(s)}+\tilde{\bGamma}^{(s)}\widehat{\Ab}^{(s)},
\qquad
\bar{\Ub}^{(s)}
=
\tilde{\Ub}^{(s)}-\Xb^{(s)}(\widehat{\Ab}^{(s)})^{\T},
\]
and update the collection as
$\mathcal{B}_s=\mathcal{B}_{s-1}\cup\{\bar{\Bb}^{(s)}\}$. 
After aligning all sources, we average the available aligned
covariate-effect estimates for each item:
$
\bar{\bbeta}_j
=
|\{s:j\in\cQ_s\}|^{-1}
\sum_{s:\,j\in\cQ_s}
\bar{\bbeta}_j^{(s)},
$
which together form the matrix $\bar{\Bb}$.
We also stack the aligned latent factor estimators
$\bar{\Ub}^{(s)}$ across sources, ordered by their subject
indices, to obtain $\bar{\Ub}$.

\begin{algorithm}[htbp]
\caption{Estimate-then-align estimation}
\label{alg_estimate_then_align}
\renewcommand{\algorithmicrequire}{\textbf{Input:}}
\begin{algorithmic}[1]
\REQUIRE Multi-source data $\{(y_{ij},\bX_i):i\in\cI_s,j\in\cQ_s\}_{s=1}^L$. 
 \STATE For each $s\in[L]$, compute source-specific estimators
 $(\hat{\Bb}^{(s)},\hat{\bGamma}^{(s)},\hat{\Ub}^{(s)})$
 from~\eqref{eq:initial source specific}.
 \STATE Initialize $\tilde{\bGamma}^{(1)}\gets\hat{\bGamma}^{(1)}$,
 $\tilde{\Ub}^{(1)}\gets\hat{\Ub}^{(1)}$, and
 $\mathcal{C}_1\gets\{\tilde{\bGamma}^{(1)}\}$.
 \FOR{$s=2,\ldots,L$}
  \STATE Set shared item set $\cO_s\gets\cQ_s\cap(\bigcup_{m<s}\cQ_m)$.
  \STATE For $j\in\cO_s$, set
  $\hat{\bgamma}_j^{\dagger,(s-1)}\gets
  \dfrac{\sum_{m<s:\,j\in\cQ_m}\tilde{\bgamma}_j^{(m)}}
  {|\{m<s:j\in\cQ_m\}|}$ to form $\hat{\bGamma}^{\dagger}_{\cO_s}$.
  \STATE Compute transformation matrix $\hat{\Wb}^{(s-1,s)}\gets
  \argmin_{\Gb\in\RR^{K\times K}}
  \|\hat{\bGamma}^{(s)}_{\cO_s}\Gb
  -\hat{\bGamma}^{\dagger}_{\cO_s}\|_F^2$.
  \STATE Set $\tilde{\bGamma}^{(s)}\gets
  \hat{\bGamma}^{(s)}\hat{\Wb}^{(s-1,s)}$ and
  $\tilde{\Ub}^{(s)}\gets
  \hat{\Ub}^{(s)}(\hat{\Wb}^{(s-1,s)})^{-\T}$.
  \STATE Update $\mathcal{C}_s\gets
  \mathcal{C}_{s-1}\cup\{\tilde{\bGamma}^{(s)}\}$.
 \ENDFOR
 \STATE For $j\in[q]$, set $\hat{\bgamma}_j^{\dagger}\gets
 \dfrac{\sum_{m:\,j\in\cQ_m}\tilde{\bgamma}_j^{(m)}}
 {|\{m\in[L]:j\in\cQ_m\}|}$ to form $\hat{\bGamma}^{\dagger}$.
 \STATE Initialize $\bar{\Bb}^{(1)}\gets\hat{\Bb}^{(1)}$,
 $\bar{\Ub}^{(1)}\gets\tilde{\Ub}^{(1)}$, and
 $\mathcal{B}_1\gets\{\bar{\Bb}^{(1)}\}$.
 \FOR{$s=2,\ldots,L$}
  \STATE For $j\in\cO_s$, set
  $\hat{\bbeta}_j^{\dagger,(s-1)}\gets
  \dfrac{\sum_{m<s:\,j\in\cQ_m}\bar{\bbeta}_j^{(m)}}
  {|\{m<s:j\in\cQ_m\}|}$ to form $\hat{\Bb}^{\dagger}_{\cO_s}$.
  \STATE Compute transformation matrix $\widehat{\Ab}^{(s)}\gets
  \argmin_{\Ab\in\RR^{K\times p}}
  \|\hat{\Bb}^{(s)}_{\cO_s}
  +\tilde{\bGamma}^{(s)}_{\cO_s}\Ab
  -\hat{\Bb}^{\dagger}_{\cO_s}\|_F^2$.
  \STATE Set $\bar{\Bb}^{(s)}\gets
  \hat{\Bb}^{(s)}+\tilde{\bGamma}^{(s)}\widehat{\Ab}^{(s)}$ and
  $\bar{\Ub}^{(s)}\gets
  \tilde{\Ub}^{(s)}-\Xb^{(s)}(\widehat{\Ab}^{(s)})^\T$.
  \STATE Update $\mathcal{B}_s\gets
  \mathcal{B}_{s-1}\cup\{\bar{\Bb}^{(s)}\}$.
 \ENDFOR
 \STATE For $j\in[q]$, set $\bar{\bbeta}_j\gets
 \dfrac{\sum_{m:\,j\in\cQ_m}\bar{\bbeta}_j^{(m)}}
 {|\{m\in[L]:j\in\cQ_m\}|}$ to form $\bar{\Bb}$.
 \STATE Form $\bar{\Ub}$ by stacking $\bar{\Ub}^{(s)}$
 according to the subject indices $\cI_s$.
 \STATE Compute $\widehat{\Db}\gets
 \{(\hat{\bGamma}^{\dagger})^\T\hat{\bGamma}^{\dagger}\}^{-1}
 (\hat{\bGamma}^{\dagger})^\T\bar{\Bb}$.
 \STATE Set $\hat{\Bb}\gets\bar{\Bb}-\hat{\bGamma}^{\dagger}\widehat{\Db}$
 and $\hat{\Ub}^{\dagger}\gets\bar{\Ub}+\Xb\widehat{\Db}^\T$.
 \STATE Compute $\hat{\bSigma}_U\gets n^{-1}(\hat{\Ub}^{\dagger})^\T\hat{\Ub}^{\dagger}$ and
 $\hat{\bSigma}_\Gamma\gets q^{-1}(\hat{\bGamma}^{\dagger})^\T\hat{\bGamma}^{\dagger}$; set
 $\hat{\Gb}\gets\hat{\bSigma}_U^{-1/2}\hat{\Ob}$, where $\hat{\Ob}$ contains the ordered eigenvectors of
 $\hat{\bSigma}_U^{1/2}\hat{\bSigma}_\Gamma\hat{\bSigma}_U^{1/2}$.
 \STATE Set $\hat{\bGamma}\gets\hat{\bGamma}^{\dagger}\hat{\Gb}^{-\T}$ and
 $\hat{\Ub}\gets\hat{\Ub}^{\dagger}\hat{\Gb}$.
 \STATE Return $(\hat{\Bb},\hat{\bGamma},\hat{\Ub})$.
\end{algorithmic}
\end{algorithm}

\noindent {\bf Global Normalization.}
We make a final adjustment to normalize estimators $(\hat\bGamma^{\dagger}, \bar\Bb, \bar\Ub)$ so that they satisfy the global identifiability conditions in Section~\ref{sec:model}.
We first remove the remaining common shift by estimating the global shift matrix
$
\widehat{\Db}
=
\argmin_{\Db}
\|
\bar{\Bb}-\hat{\bGamma}^{\dagger}\Db
\|_F^2
$
and setting
$
\hat{\Bb}
=
\bar{\Bb}-\hat{\bGamma}^{\dagger}\widehat{\Db}$ and
$\hat{\Ub}^{\dagger}
=
\bar{\Ub}+\Xb\widehat{\Db}^\T.
$
Such adjustment ensures that
$(\hat{\bGamma}^{\dagger})^\T\hat{\Bb}=\mathbf{0}$.
Then, to address the rotational indeterminacy, we apply a transformation of the form~\eqref{eq:alignment issue} without a shift.
Let
$\hat{\bSigma}_U=n^{-1}(\hat{\Ub}^{\dagger})^\T\hat{\Ub}^{\dagger}$, $\hat{\bSigma}_\Gamma=q^{-1}(\hat{\bGamma}^{\dagger})^\T\hat{\bGamma}^{\dagger}$, and $\hat{\Ob}$ be the matrix containing orthonormal eigenvectors of $\hat{\bSigma}_U^{1/2}\hat{\bSigma}_\Gamma\hat{\bSigma}_U^{1/2}$, ordered by decreasing eigenvalue, and define $\hat{\Gb}=\hat{\bSigma}_U^{-1/2}\hat{\Ob}$. 
The final estimators of the loadings and latent factors are
\begin{equation}
\hat{\bGamma}=\hat{\bGamma}^{\dagger}\hat{\Gb}^{-\T},
\qquad
\hat{\Ub}=\hat{\Ub}^{\dagger}\hat{\Gb}.
\label{eq:global-normalization}
\end{equation}
The resulting estimators satisfy
$\hat{\bGamma}^\T\hat{\Bb}=\mathbf{0}$,
$n^{-1}\hat{\Ub}^\T\hat{\Ub}=\Ib_K$, and
$q^{-1}\hat{\bGamma}^\T\hat{\bGamma}$ is diagonal
with entries in decreasing order.
Together, $(\hat{\Bb},\hat{\bGamma},\hat{\Ub})$ are the estimators of the global model parameters.
The complete estimate-then-align procedure is summarized
in Algorithm~\ref{alg_estimate_then_align}.

\section{Theoretical Results}
\label{sec:theory}

In this section, we establish the estimation consistency and
asymptotic normality of the proposed estimators for the factor
loadings, covariate effects, and latent factors.
Since the integrated estimators are constructed by sequentially aligning source-specific estimators, their statistical properties depend not only on the sizes of individual data sources, 
but also on the extent of item overlap across sources and the propagation of estimation errors through alignment steps.

Let $\bphi^*=(\Bb^*,\bGamma^*,\Ub^*)$ denote the true
parameters under model~(1), satisfying the global identifiability
conditions in Section~2. For each source $s$,  write
$(\Bb^*_{\cQ_s},\bGamma^*_{\cQ_s},
\Ub^*_{\cI_s})$ for the corresponding parameter submatrices. 
We first introduce the regularity conditions needed
to establish the theoretical properties of the source-specific estimators.

\begin{assumption}
\label{assumption:boundedness}
For each $s\in[L]$, the following conditions hold for a constant $M>0$.
\begin{enumerate}[(i)]
\item The true factors and loadings satisfy
$\|\Ub^*\|_{2,\infty}\le M$ and
$\|\bGamma^*\|_{2,\infty}\le M$. As $n_s,q_s\to\infty$, $n_s^{-1}(\Ub^*_{\cI_s})^\T\Ub^*_{\cI_s}
\rightarrow \bSigma_{u,(s)}^*$ and $q_s^{-1}(\bGamma^*_{\cQ_s})^\T\bGamma^*_{\cQ_s}
\rightarrow \bSigma_{\gamma,(s)}^*$, with both limiting matrices positive definite.

\item
The matrix $
\bSigma_{x,(s)}= n_s^{-1}\sum_{i\in\cI_s}\bX_i\bX_i^\T
$ satisfies $\kappa^{-1}
\le \lambda_{\min}(\bSigma_{x,(s)})
\le \lambda_{\max}(\bSigma_{x,(s)})
\le \kappa$ for some constant $\kappa>0$.
Also, $\|\bX_i\|_\infty\le M$ and
$|(\bbeta_j^*)^\T\bX_i|\le M$ uniformly in $i$ and $j$.
In addition, 
$\max_{s\in[L]}\|
\{n_s^{-1}(\Ub^*_{\cI_s})^\T\Xb^{(s)}\}$
$\{n_s^{-1}(\Xb^{(s)})^\T\Xb^{(s)}\}^{-1}
\|_{1,\infty}
\le M.
$



\item The limit
$\bSigma_{ux,(s)}^*=
\lim_{n_s\to\infty}n_s^{-1}
\sum_{i\in\cI_s}\bU_i^*\bX_i^\T$
exists. The eigenvalues of
$
\{
\bSigma_{u,(s)}^*
-\bSigma_{ux,(s)}^*
\bSigma_{x,(s)}^{-1}
(\bSigma_{ux,(s)}^*)^\T
\}
\bSigma_{\gamma,(s)}^*
$
are bounded away from zero and have
pairwise gaps bounded away from zero.
In addition, the diagonal entries of
$q^{-1}(\bGamma^*)^\T\bGamma^*$
are distinct, with gaps between consecutive
entries bounded away from zero.

\end{enumerate}
\end{assumption}

Assumption~\ref{assumption:boundedness}(i)--(ii) imposes standard boundedness
and nondegeneracy conditions for generalized factor models.  Assumption~\ref{assumption:boundedness}(iii) allows dependence between
the latent factors and observed covariates while keeping the projection
and normalization maps locally identifiable. 

\begin{assumption}
\label{assumption:smoothness}
Conditional on the latent factors and covariates, the observed responses are
independent.  The log-likelihood contribution $\ell_{ij}(w)$ is three times
differentiable near $w_{ij}^*$, and for constants $M<\infty$, $\xi\ge4$, and
$0<b_L<b_U<\infty$, $
\EE \ell_{ij}'(w_{ij}^*)=0,$ $
\EE|\ell_{ij}'(w_{ij}^*)|^\xi\le M,$ $
\|\ell_{ij}'(w_{ij}^*)\|_{\varphi_1}\le M,$
and $b_L\le-\ell_{ij}''(w)\le b_U$ and $|\ell_{ij}'''(w)|\le b_U$ on that
neighborhood.
\end{assumption}

Assumption~\ref{assumption:smoothness} imposes standard regularity
conditions on the log-likelihood functions~\citep{du2025simultaneous,ouyang2024statistical}. Specifically, the moment conditions and tail bounds ensure the concentration of the scores. In addition, the boundedness condition on derivatives helps establish local positive definiteness of the Hessian.
These conditions are satisfied by commonly used generalized factor models.
For example, under the logistic model, the scores and their
derivatives are uniformly bounded.
The conditions also hold for Gaussian models with fixed positive
variance and Poisson models with a log link, under bounded linear
predictors.

We next introduce conditions specific to the integration of multiple data sources.
Throughout the theoretical analysis, we consider a fixed and pre-specified ordering of
the sources.
Recall that, for $s\geq2$,
$\cO_s=\cQ_s\cap(\cQ_1\cup\cdots\cup\cQ_{s-1})$
denotes the set of items shared by source $s$ and the preceding
sources, with $q_s^\dagger=|\cO_s|$.
For convenience, set $\cO_1=\cQ_1$ and $q_1^\dagger=q_1$.
To characterize the estimation errors arising from source-specific estimation, we define
$\zetanqp^{(s)}
=\{\sqrt{p\log(q_sp)/n_s}+\sqrt{\log n_s/q_s}\}^{-1}$,
whose inverse is the convergence rate of the
source-specific parameter estimators. Furthermore, to quantify the accumulation of estimation errors, for $s=1,\ldots,L+1$, define
\begin{align}
R_s
=
\sum_{t=1}^{s-1}
q_t^{1/2}(\zetanqp^{(t)})^{-1}
\prod_{m=\max(2,t)}^{s-1}
\left(1+\sqrt{\frac{q_m}{q_m^\dagger}}\right),
\label{eq:cumulative error}
\end{align}
where $q_t^{1/2}(\zetanqp^{(t)})^{-1}$ characterizes
the convergence rate of the source-specific loading and
covariate effect estimators in Frobenius norm, and the multiplicative factor $1+(q_s/q_s^\dagger)^{1/2}$ arises from estimating the alignment transformation based on $q_s^\dagger$ shared items and propagating its estimation error to the full set of $q_s$ items.

\begin{assumption} 
\label{assumption:overlapping}
\begin{enumerate}[(i)]
   \item Under the pre-specified ordering of the sources, 
   there exists a constant $c>0$ such that $
\lambda_{\min}\left\{
(q_s^\dagger)^{-1}
(\bGamma_{\cO_s}^*)^\top \bGamma_{\cO_s}^*
\right\} \geq c$
for all $s=2,\ldots,L$.

\item 
For each $s=2,\ldots,L$,  $
({p}/{q_s^\dagger})^{1/2}
\{
q_s^{1/2}(\zetanqp^{(s)})^{-1}+R_s
\}
\longrightarrow 0.$

\item For some sufficiently small $\epsilon>0$ and sufficiently large $\xi$,
\[
\max_{s\in[L]}
\left\{
\frac{p(n_sq_s)^{\epsilon+3/\xi}}{\sqrt{n_s\wedge(pq_s)}},
\frac{p(\max_{t\in[L]}n_t)^{1/2}(n_sq_s)^{3/\xi}}
{(\zetanqp^{(s)})^2},
\frac{p^{3/2}(\max_{t\in[L]}q_t)^{1/2}(n_sq_s)^{3/\xi}}
{(\zetanqp^{(s)})^2}
\right\}\to0.
\]
\end{enumerate}

\end{assumption}

Assumption~\ref{assumption:overlapping} imposes conditions on the item parameters associated with shared items across sources and the relative sizes of the data sources for multi-source estimation and inference.
Under a pre-specified ordering of sources, Assumption~\ref{assumption:overlapping}(i) requires each source to share sufficiently informative
items with the preceding sources, so that the alignment
transformations can be reliably identified.
Assumption~\ref{assumption:overlapping}(ii) is a scaling condition needed for establishing parameter estimation consistency. It characterizes the number of shared items required for consistent
estimation of the alignment transformations, where $R_s$
captures the cumulative estimation error propagated from
preceding sources.
To illustrate, consider a balanced two-source setting with
$n_1=n_2=n/2$ and $q_1=q_2\asymp q$.
In this case,
$R_2=q_1^{1/2}(\zetanqp^{(1)})^{-1}$
and $\zetanqp^{(1)}=\zetanqp^{(2)}$,
so the condition of part (ii)
reduces to
$
q_2^\dagger \gg p q(\zetanqp^{(1)})^{-2}.
$
In particular, when $n\asymp q$ and $p$ is fixed,
the condition becomes $q_2^\dagger/\log q\to\infty$.
Thus, Assumption~\ref{assumption:overlapping}(ii) allows the proportion of shared items to vanish as the source sizes increase.
Assumption~\ref{assumption:overlapping}(iii) imposes additional scaling conditions for asymptotic
normality of the proposed estimators. It ensures uniform consistency of the source-specific estimators
and controls higher-order errors in the asymptotic expansions
used for inference.

\begin{theorem}[Estimation consistency]
\label{thm:consistency of aligned estimates}
Suppose Assumptions~\ref{assumption:boundedness}, \ref{assumption:smoothness}, and \ref{assumption:overlapping}(i)(ii) hold, with $L$ fixed.
Recall that $R_s$ is the cumulative error term defined
in~\eqref{eq:cumulative error}. Then, we have
\begin{align}
(qp)^{-1/2}\|\hat{\Bb}-\Bb^*\|_F
&=O_p\left(q^{-1/2}R_{L+1}\right),
\label{eq:relaxed-B-rate}\\
q^{-1/2}\|\hat{\bGamma}-\bGamma^*\|_F
+n^{-1/2}\|\hat{\Ub}-\Ub^*\|_F
&=O_p\Bigg(
\sum_{s=1}^L\sqrt{\frac{n_s}{n}}(\zetanqp^{(s)})^{-1}
+\sqrt{\frac{p}{q}}R_{L+1}
\nonumber\\
&\qquad+
\sum_{s=2}^L\sqrt{\frac{n_s}{nq_s^\dagger}}
\left\{
q_s^{1/2}(\zetanqp^{(s)})^{-1}+R_s
\right\}
\Bigg).
\label{eq:relaxed-U-rate}
\end{align}
\end{theorem}

Theorem~\ref{thm:consistency of aligned estimates} characterizes how the convergence rates of the integrated
estimators depend on the size of individual sources and the shared items across sources. In particular, the cumulative error term $R_{L+1}$ captures
both the estimation errors originating within individual sources
and their propagation through alignment steps. 
As reflected by the multiplicative factors
$1+(q_s/q_s^\dagger)^{1/2}$ in~\eqref{eq:cumulative error}, a smaller number of shared items may lead to a larger
error bound. 
In the balanced two-source setting discussed after Assumption~\ref{assumption:overlapping}, with $n\asymp q$
and fixed $p$, the convergence rate bounds for all three integrated estimators reduce to
$
O_p(({\log q}/{q_2^\dagger})^{1/2}).
$
Thus, consistent estimation remains possible when the number of shared items is substantially
smaller than the total number of items as long as it 
grows faster than $\log q$.

When the number of shared items is proportional to the
number of items in each source, that is,
$q_s^\dagger\asymp q_s$ for $s\geq 2$,
 $n_s/n$ and $q_s/q$ are bounded away
from zero, the convergence rate bounds for all three estimators
reduce to $O_p\{\sqrt{p\log(qp)/n}+\sqrt{(\log n)/q}\}$,
which is the source-specific convergence rates (see Section A.1 of the Supplementary Materials).
Thus, with a sufficient proportion of shared items, the alignment
procedure incurs no additional loss in the order of convergence.
For the loading and latent factor estimators, these rates are
comparable to the existing results for factor models without
covariate adjustment under regular missingness patterns
~\citep{xiong2023large, su2025inference}.

Next, we establish the asymptotic normality of the integrated
estimators.
As these estimators are obtained by aligning source-specific
estimators, their uncertainty arises from both source-specific
estimation and the estimation of cross-source alignment
transformations.
The following theorem establishes the asymptotic distributions
of the integrated estimators and shows that the additional uncertainty introduced by cross-source alignment is asymptotically negligible.

\begin{theorem}[Asymptotic normality]
\label{thm:asymptotic-normality}
Suppose Assumptions~\ref{assumption:boundedness}--\ref{assumption:overlapping}
hold, $L$ is fixed, and $n_s,q_s\to\infty$ for all $s\in[L]$.
Let $\Vb_{\gamma,j}$, $\Vb_{\beta,j}$, and $\Vb_{u,i}$
be the covariance matrices defined in
\eqref{eq:gamma-asymptotic-covariance}--\eqref{eq:U-asymptotic-covariance}
below.
If
$\max_{s\in[L]}n_s/
(\min_{s\in[L]}n_s\cdot\min_{s\in[L]}q_s^\dagger)\to0$,
then, for every fixed item $j$ and any deterministic sequence
of unit vectors $\ba_p\in\RR^p$,
\begin{align*}
\Vb_{\gamma,j}^{-1/2}
(\hat{\bgamma}_j-\bgamma_j^*)
&\overset{d}{\longrightarrow}\cN(\zero_K,\Ib_K),\\
\ba_p^\T\Vb_{\beta,j}^{-1/2}
(\hat{\bbeta}_j-\bbeta_j^*)
&\overset{d}{\longrightarrow}\cN(0,1).
\end{align*}
For the latent factors, if
$p^2\max_{s\in[L]}q_s/
(\min_{s\in[L]}n_s\cdot\min_{s\in[L]}q_s^\dagger)\to0$,
then, for every fixed subject $i\in\cI_s$, $s\in[L]$,
\[
\Vb_{u,i}^{-1/2}
(\hat{\bU}_i-\bU_i^*)
\overset{d}{\longrightarrow}\cN(\zero_K,\Ib_K).
\]
\end{theorem}

To characterize the covariance matrices in
Theorem~\ref{thm:asymptotic-normality}, let
$\bSigma_{j,\vartheta}^{(ss)}$ denote the asymptotic covariance
matrix of $\sqrt{n_s}(\hat\bgamma_{j,(s)}^\T,
\hat\bbeta_{j,(s)}^\T)^\T$ for $s\in\cR_j$,
with $\bSigma_{\gamma,j}^{(ss)}$ denoting its submatrix
corresponding to the loading parameters.
Similarly, let $\bSigma_{u,i}^{(s)}$ denote the asymptotic
covariance matrix of $\sqrt{q_s}\hat\bU_{i,(s)}$ for $i\in\cI_s$.
Their explicit expressions are given in Section~C of the
Supplementary Material.
Let $\Wb^{(s-1,s)}$, $\Ab^{(s)*}$, $\Db^*$, and $\Gb^*$
denote the population counterparts of $\hat{\Wb}^{(s-1,s)}$,
$\widehat{\Ab}^{(s)}$, $\widehat{\Db}$, and $\hat{\Gb}$,
respectively.
Accounting for the alignment, aggregation, and global
normalization in the estimation procedure, we have
\begin{align}
\Vb_{\gamma,j}
&=r_j^{-2}(\Gb^*)^{-1}
\big\{
\sum_{s\in\cR_j}n_s^{-1}
\{\Wb^{(s-1,s)}\}^\T
\bSigma_{\gamma,j}^{(ss)}
\Wb^{(s-1,s)}
\big\}
(\Gb^*)^{-\T},
\label{eq:gamma-asymptotic-covariance}\\
\Vb_{\beta,j}
&=r_j^{-2}\sum_{s\in\cR_j}n_s^{-1}
\big(
(\Ab^{(s)*}-\Db^*)^\T
\{\Wb^{(s-1,s)}\}^\T,\ \Ib_p
\big)
\bSigma_{j,\vartheta}^{(ss)}
\nonumber\\
&\qquad\times
\big(
(\Ab^{(s)*}-\Db^*)^\T
\{\Wb^{(s-1,s)}\}^\T,\ \Ib_p
\big)^\T,
\label{eq:beta-aggregate-asymptotic-covariance}\\
\Vb_{u,i}
&=q_s^{-1}(\Gb^*)^\T
\{\Wb^{(s-1,s)}\}^{-1}
\bSigma_{u,i}^{(s)}
\{\Wb^{(s-1,s)}\}^{-\T}
\Gb^*.
\label{eq:U-asymptotic-covariance}
\end{align}
For statistical inference, we construct plug-in covariance
estimators by substituting the estimated transformation matrices
and the corresponding source-specific covariance estimators
into~\eqref{eq:gamma-asymptotic-covariance}--\eqref{eq:U-asymptotic-covariance}.
Details of covariance estimation are provided in Section~C
of the Supplementary Material.

The additional scaling conditions in
Theorem~\ref{thm:asymptotic-normality} characterize the number
of shared items required for the estimation errors in the
alignment transformations to be asymptotically negligible.
For inference on the item parameters, the overlap requirement
depends on the relative sample sizes across sources, whereas
for inference on the latent factors, it further depends on
the number of items and the covariate dimension.
When the source sizes are comparable, that is,
$n_s\asymp n$ and $q_s\asymp q$ for all $s\in[L]$,
the two conditions reduce to
$\min_{s\in[L]}q_s^\dagger\to\infty$ and
$p^2q/(n\min_{s\in[L]}q_s^\dagger)\to0$, respectively,
both of which are implied by
Assumption~\ref{assumption:overlapping}(ii).
Thus, in such a setting with comparable source sizes, statistical inference does not impose
additional requirements on the number of shared items beyond
those needed for estimation consistency.

\section{Simulation}
\label{sec:simulation}


In this section, we evaluate the finite-sample performance of the proposed estimate-then-align method.
We focus on the logistic generalized factor model with
$p_{ij}(y\mid w_{ij})
    =\exp(w_{ij}y)/(1+\exp(w_{ij}))$
where $w_{ij}=(\bgamma_j^*)^{\T}\bU_i^*+(\bbeta_j^*)^{\T}\bX_i$. Our goal is to demonstrate the performance of the proposed method
and the validity of the asymptotic inference results under different block-wise observation patterns.

We first describe the simulation setup.
We set the covariate dimension $p=5$, factor dimension $K=2$,
and total number of subjects $n=3000$, and vary the number of items
over $q\in\{400,800,1600\}$.
We set the first column of $\Xb$ to ones 
and independently generate the rows of remaining part of $\Xb$ from  $\cN(\bm0,\Ib_{p-1})$ and rows of the initial latent factors $\Ub_0$ from $\cN(\bm0,\Ib_K)$, respectively.
To construct the loading matrix $\bGamma$, we let each item $j$
load only on factor $k_j=((j-1)\bmod K)+1$, with
$\gamma_{jk_j}=s_{k_j}u_j$, where
$u_j\sim\operatorname{Unif}[0.5,1.5]$ independently and
$(s_1,s_2)=(\sqrt{1.5},\sqrt{0.5})$ and all other entries are zero. 
This construction yields a diagonal
$q^{-1}\bGamma^\T\bGamma$ with distinct entries that are
decreasing.
For the initial coefficient matrix $\Bb_0$, we set all intercepts
to zero. For each covariate $h=1,\ldots,p-1$, we set
$(\Bb_0)_{j,h+1}=1$ for $j=5h-4,\ldots,5h$,
with all other entries equal to zero.
Finally, we normalize the initial factor matrix $\Ub_0$ and
coefficient matrix $\Bb_0$ by setting
$\Ub=\Ub_0(n^{-1}\Ub_0^\T\Ub_0)^{-1/2}$ and
$\Bb=(\Ib_q-\cP_{\Gamma})\Bb_0$,
so that the identifiability conditions in
Section~\ref{sec:model} hold.

\begin{figure}[htbp]
    \centering
    \includegraphics[width=0.7\linewidth]{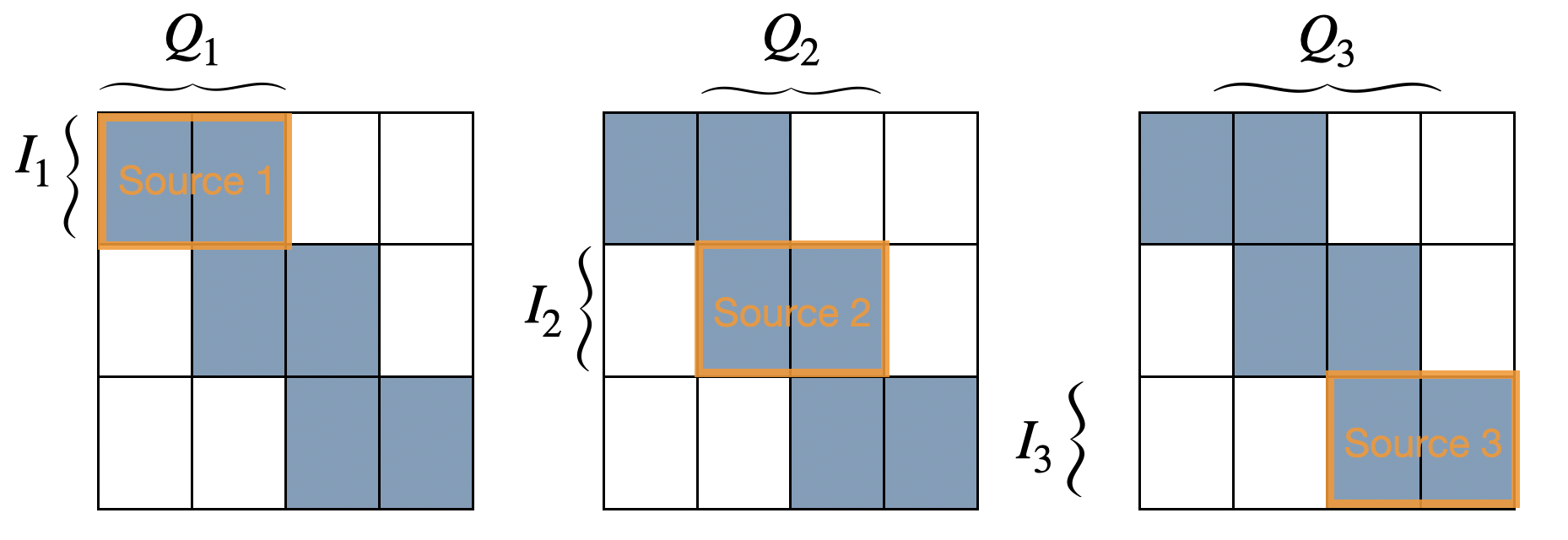}
  \caption{Three-source block-wise observation pattern.
Sources 1 and 3 have disjoint item sets, while Source 2
connects them through pairwise overlaps.
The endpoints $a$ and $b$ determine the respective overlap sizes.}
    \label{fig:obs Snew}
\end{figure}

We consider
three sources with disjoint subject sets, each containing
$n_1=n_2=n_3=n/3=1000$ subjects.
Each source observes $q/2$ items, so that
$q_1=q_2=q_3=q/2\in\{200,400,800\}$.
Specifically, we set
$\cQ_1=\{1,\ldots,q/2\}$,
$\cQ_3=\{q/2+1,\ldots,q\}$, and
$\cQ_2=\{a,\ldots,b\}$,
where $b=a+q/2-1$ and $2\leq a\leq q/2$.
Under this construction, Sources 1 and 3 have no common items,
while Source 2 overlaps with both sources and connects them.
The corresponding overlap sizes are
$|\cQ_1\cap\cQ_2|=q/2-a+1$ and
$|\cQ_2\cap\cQ_3|=b-q/2=a-1$,
with $\cQ_1\cap\cQ_3=\varnothing$.
For each fixed \(q\), we vary \(a\) and \(b\) such that the proportion of items in Source 2 that overlap with Source 1, \(q_2^{\dagger}/q_2\), takes values in \(\{5\%,10\%,50\%\}\), with the remaining proportion, \(1-q_2^{\dagger}/q_2\), overlapping with Source 3.
Such settings allow us to examine how the number of items
and the size of overlap between sources affect estimation accuracy and
statistical inference.
Figure~\ref{fig:obs Snew} illustrates the observation pattern.


For each setting, we apply the proposed method to estimate
the loading matrix $\bGamma^*$, covariate effects $\Bb^*$,
and latent factors $\Ub^*$, and construct nominal 95\%
confidence intervals for their individual components.
We report empirical coverage probabilities based on
100 replications. For the loading and covariate-effect parameters of shared items, we additionally compare the mean confidence interval widths
obtained from source-specific estimation before alignment
and integrated estimation after alignment.

\begin{figure}[H]
    \centering
    \includegraphics[width=0.45\linewidth,trim=4bp 2bp 6bp 8bp,clip]{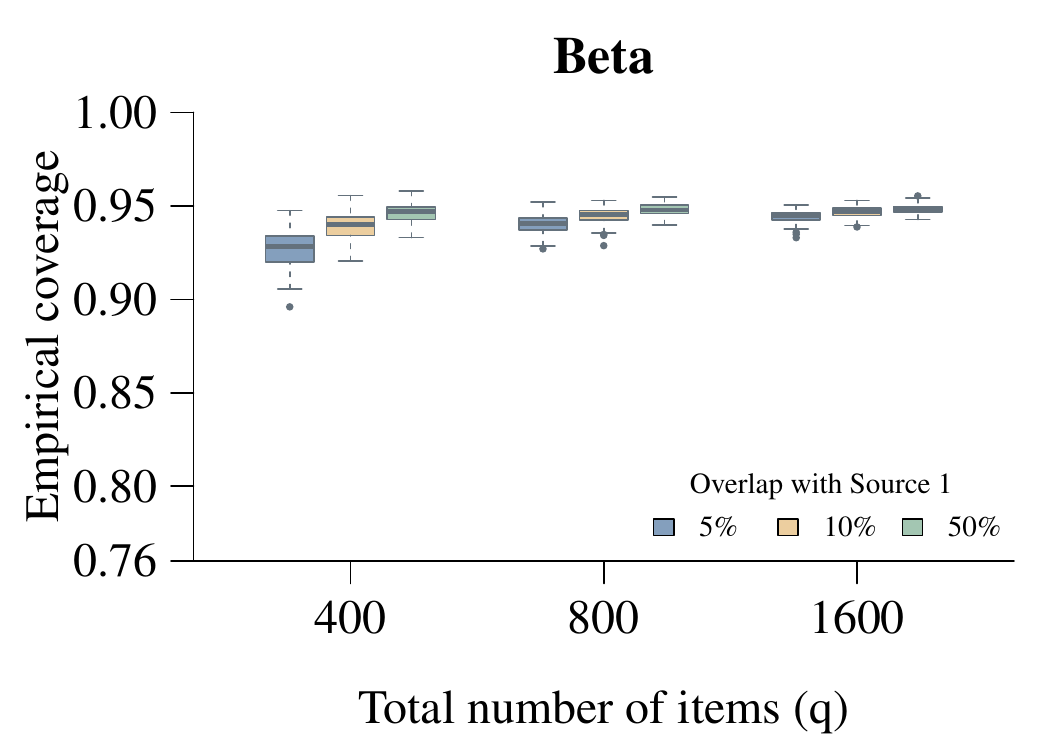}
    \includegraphics[width=0.45\linewidth,trim=4bp 2bp 6bp 8bp,clip]{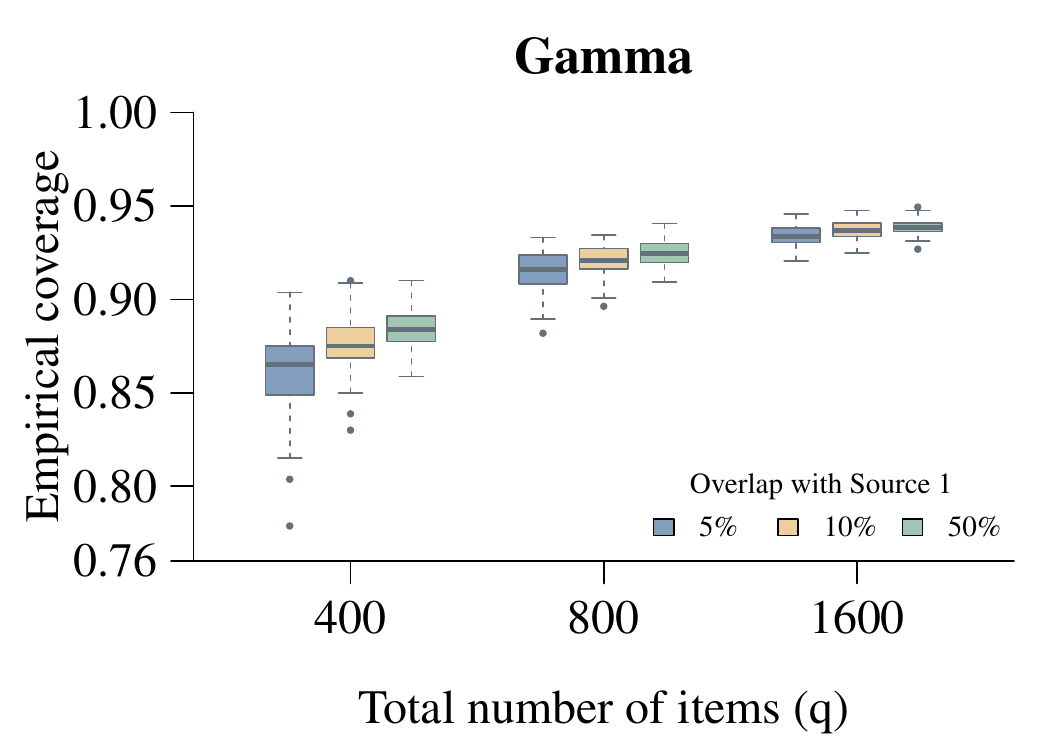}
    \includegraphics[width=0.45\linewidth,trim=4bp 2bp 6bp 8bp,clip]{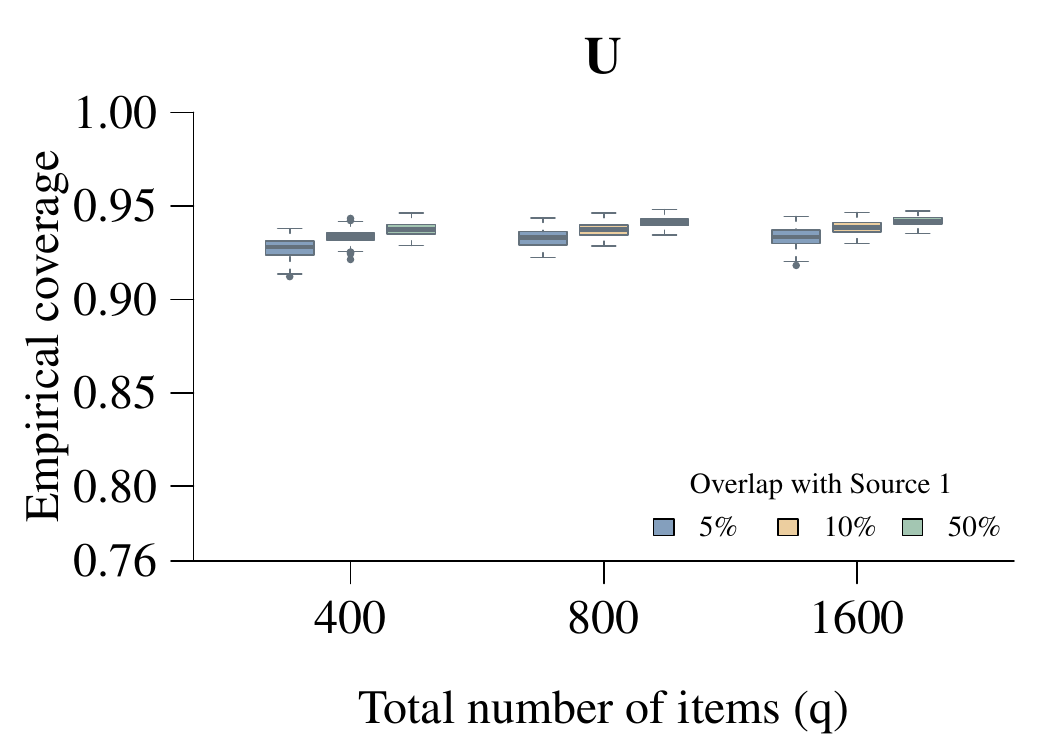}
    \caption{Empirical coverage of nominal 95\% confidence intervals. }
    \label{fig:coverage-comparison}
\end{figure}

Figure~\ref{fig:coverage-comparison} shows the empirical coverage
probabilities of the nominal 95\% confidence intervals under
different settings.
As the total number of items $q$ increases, coverage generally
improves and approaches the nominal 95\% level.
The improvement is particularly pronounced for the loading parameters,
whose confidence intervals show undercoverage at smaller $q$,
but gradually approach the nominal coverage level as $q$ increases.
The confidence intervals for covariate effects and latent factors
achieve coverage close to the nominal level across all settings,
with relatively modest improvements as $q$ increases.

Moreover, at each fixed $q$, more balanced item overlap between sources generally
yield higher coverage. 
The improvement from smaller overlap proportions (5\% and 10\%)
to the balanced setting (50\%) is more pronounced at $q=400$
than at $q=800$ or $1600$. 
The results for proportions above 50\% simply mirror those for the corresponding complementary proportions below 50\%, arising from the symmetry in the simulation design.
For example, a 10\% overlap with Source 1 yields results similar to those for a 90\% overlap with Source 1 because, in both settings, Source 2 shares 10\% of its items with one of Sources 1 and 3 and 90\% with the other.

Table~\ref{tab:shared-ci-lengths} compares the mean confidence
interval widths for shared items before and after alignment. 
For the before alignment estimator, confidence intervals are
constructed following the single-source inference framework
in~\citet{ouyang2024statistical}.
Across all settings, the integrated confidence intervals are
much shorter than the source-specific intervals
for both loading parameters and covariate effects. 
These results imply an efficiency gain from integrating
information across sources through the proposed alignment procedure.

\begin{table}[H]
\centering
\caption{Mean widths of nominal 95\% confidence intervals
for shared items across 100 replications.}
\label{tab:shared-ci-lengths}
\begin{tabular}{rrcccc}
\toprule
 & & \multicolumn{2}{c}{$\bgamma_j$} & \multicolumn{2}{c}{$\bbeta_j$} \\
\cmidrule(lr){3-4}\cmidrule(lr){5-6}
$q$ & $q_2^\dagger/q_2$ & \begin{tabular}{c} Before \\ Alignment \end{tabular} 
       & \begin{tabular}{c} After \\ Alignment \end{tabular}
       & \begin{tabular}{c} Before \\ Alignment \end{tabular} 
       & \begin{tabular}{c} After \\ Alignment \end{tabular} 
       \\
\midrule
400 & 5\% & 0.3107 & 0.2186 & 0.2774 & 0.1964 \\
400 & 10\% & 0.3102 & 0.2182 & 0.2773 & 0.1962 \\
400 & 50\% & 0.3107 & 0.2188 & 0.2779 & 0.1966 \\
\addlinespace
800 & 5\% & 0.3077 & 0.2170 & 0.2762 & 0.1955 \\
800 & 10\% & 0.3078 & 0.2171 & 0.2764 & 0.1955 \\
800 & 50\% & 0.3076 & 0.2176 & 0.2771 & 0.1960 \\
\addlinespace
1600 & 5\% & 0.3053 & 0.2177 & 0.2761 & 0.1953 \\
1600 & 10\% & 0.3051 & 0.2172 & 0.2760 & 0.1953 \\
1600 & 50\% & 0.3063 & 0.2172 & 0.2769 & 0.1958 \\
\bottomrule
\end{tabular}
\end{table}

\section{Application to Single-Cell Data}
\label{sec:real data}



In this section, we analyze the publicly available single-cell multi-omics data from peripheral blood mononuclear cells~\citep{mimitou2021scalable,du2022robust}. The data comprise distinct sets of cells profiled using three assays:
DOGMA-seq, CITE-seq, and ASAP-seq.
Together, these assays measure three molecular modalities:
RNA expression, cell-surface protein abundance quantified by
antibody-derived tags (ADTs), and chromatin accessibility at ATAC peaks.
DOGMA-seq measures all three modalities in the same cells
\citep{mimitou2021scalable}, whereas CITE-seq measures
RNA and ADTs \citep{stoeckius2017simultaneous},
and ASAP-seq measures ADTs and ATAC
\citep{mimitou2021scalable}.
All three assays also provide observed cell-level covariates,
including cell type. 
Our goal is to integrate the multi-source data to examine the associations
between cell type and molecular measurements after accounting
for latent biological factors.

We use the proposed covariate-adjusted generalized factor model
to jointly account for observed covariates and latent variation.
The covariates include a batch indicator and indicators for B cells, CD4 T cells, CD8 T cells, dendritic cells (DC) and monocytes (Mono), with natural killer (NK) cells as the reference group.
The latent vector $\bU_i$ captures lower-dimensional variation
not explained by the observed covariates.
For each molecular feature $j$, the coefficient vector $\bbeta_j$
characterizes its association with cell type after adjusting
for latent factors, whereas the loading vector $\bgamma_j$
describes its association with the underlying latent structure.
We model RNA and ADT counts using Poisson distributions
with log links, and binary ATAC accessibility indicators
using Bernoulli distributions with logit links.
These modality-specific specifications allow the proposed
generalized factor model to accommodate mixed response types.

After preprocessing, the dataset contains 5,894 cells.
We identify features shared across the corresponding assays,
including 880 RNA features, 208 ADTs, and 26,206 ATAC peaks.
Since many ATAC peaks are highly sparse and exhibit limited variation across cells,
we retain 2,000 peaks with substantial variability in both DOGMA-seq and ASAP-seq
(see Section D in the Supplementary Material for details).
The final dataset contains 3,088 distinct features.
Table~\ref{tab:real_data_summary} summarizes the numbers of cells 
and observed features across the three sources.

\begin{table}[h!]
\centering
\caption{Summary of the single-cell multi-omics data.
RNA, ADT, and ATAC entries indicate the numbers of analyzed
features in each source; ``---'' denotes an unobserved modality.}
\label{tab:real_data_summary}
\begin{tabular}{lrrrr}
\toprule
Source & Number of cells & RNA & ADT & ATAC \\
\midrule
DOGMA & 2,449 & 880 & 208 & 2000 \\
CITE  & 1,738 & 880 & 208 & --- \\
ASAP  & 1,707 & --- & 208 & 2000 \\
\midrule
Total cells / distinct features & 5,894 & 880 & 208 & 2000 \\
\bottomrule
\end{tabular}
\end{table}

We select the latent dimension $K=3$ by applying the eigenvalue-ratio criterion \citep{ahn2013eigenvalue} to the DOGMA-seq data, as it covers all three modalities. 
With this selected dimension, we apply the proposed estimation and inference procedure to integrate the three assay-specific blocks.
We construct 95\% confidence intervals for the cell-type effects and loading parameters. For a complete-case benchmark, we also fit the same model using only the DOGMA block. This benchmark observes all three modalities but discards the additional cells and shared-feature information from CITE and ASAP.



\begin{figure}[h!]
    \centering
    \includegraphics[width=0.9\linewidth]{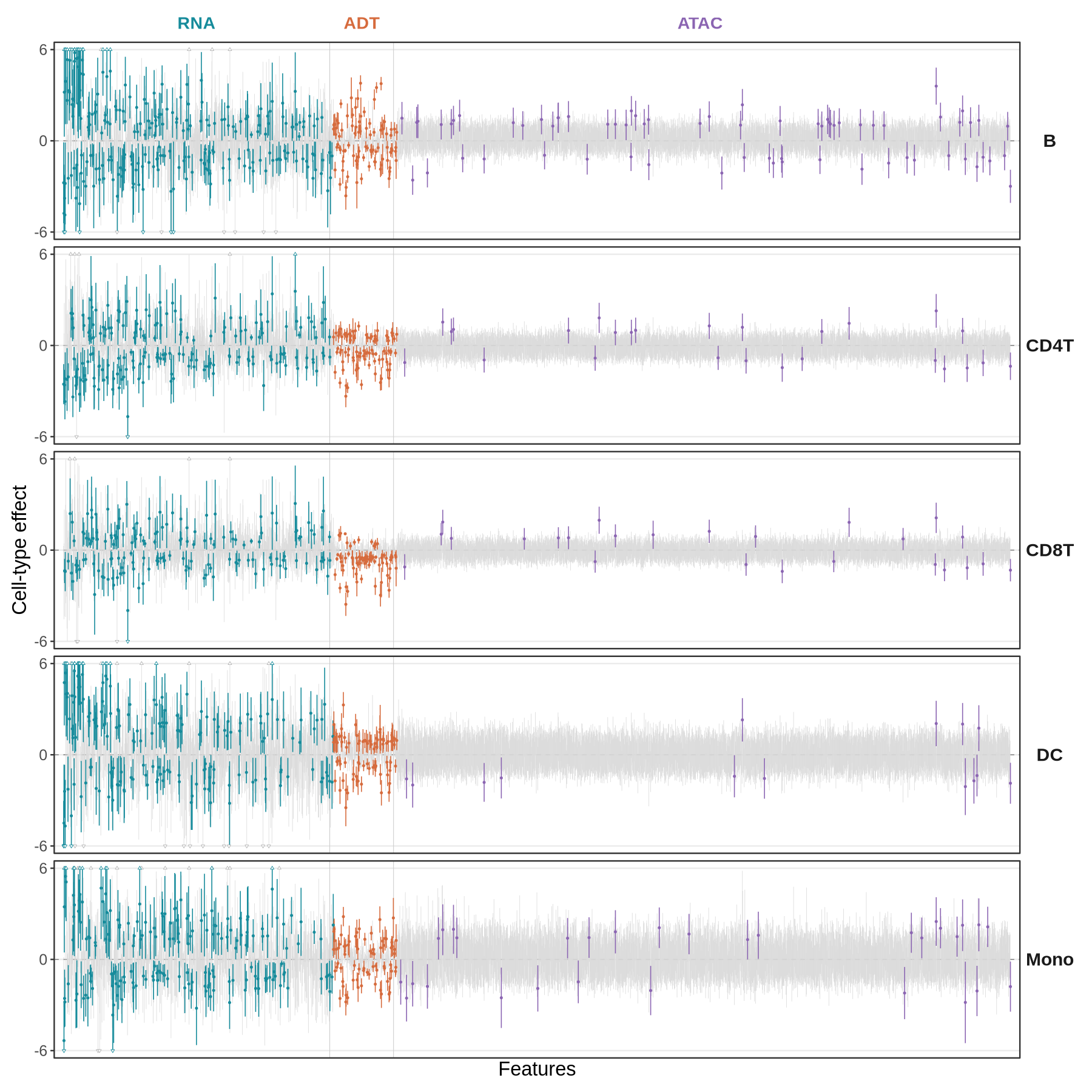}
    \caption{Estimated cell-type effects with Bonferroni-adjusted 95\% confidence intervals for B cells, CD4 T cells, CD8 T cells, dendritic cells (DC),
and monocytes (Mono). 
}
    \label{fig:celltype-effects-overview}
\end{figure}

 Figure~\ref{fig:celltype-effects-overview} presents the estimated effects and corresponding
Bonferroni-adjusted 95\% confidence intervals for five cell
types: B cells, CD4 T cells, CD8 T cells, dendritic cells (DC),
and monocytes (Mono).
Across these modalities, we observe that a higher amount of significant associations are identified
among RNA and ADT features than among ATAC peaks, which is consistent with the scientific finding on the sparsity of chromatin accessibility measurements~\citep{li2021chromatin}.
The patterns of significant associations also vary across cell types, consistent with the molecular heterogeneity of immune cell populations~\citep{hao2021integrated}.

To demonstrate the advantage of integrating multi-source data, we compare the proposed estimator with the benchmark estimator obtained using DOGMA-seq alone.
As shown in Table~\ref{tab:sc-power}, integration identifies more significant
cell-type effects across all three modalities and all five
cell types.
In particular, Table~\ref{tab:sc-integrated-only} shows selected associations that are identified as significant
only by integration method. 
For example, the proposed integration method identifies a significant positive 
effect of B-cell membership on CD20 abundance, consistent with the 
established role of CD20 as a B-cell surface marker 
\citep{pavlasova2020regulation}, whereas the analysis using DOGMA-seq 
alone fails to detect this association.
Similarly, the proposed integration method identifies significantly lower 
\textit{KLRD1} expression in monocytes relative to NK cells, in agreement 
with scientific findings on the characteristic expression of 
\textit{KLRD1} in NK cells \citep{yang2019heterogeneity}. 
These results suggest that integrating information across 
assays can help identify significant associations that may otherwise be undetected in 
single-source analysis.


\begin{table}[h!]
\centering
\caption{Number of Bonferroni-significant cell-type effects for DOGMA-seq alone
and for the integrated estimator.}
\label{tab:sc-power}
\small
\setstretch{1}
\setlength{\tabcolsep}{4.5pt}
\renewcommand{\arraystretch}{1.1}
\begin{minipage}[t]{0.48\linewidth}
\centering
\textbf{(a) Features significant in at least one cell type covariate, by modality}\par\medskip
\begin{tabular*}{\linewidth}{@{\extracolsep{\fill}}lrr@{}}
\toprule
Modality & DOGMA only & Integrated \\
\midrule
RNA  & 387 & 442 \\
ADT  & 87 & 153 \\
ATAC & 60 & 107 \\
\bottomrule
\end{tabular*}
\end{minipage}\hfill
\begin{minipage}[t]{0.48\linewidth}
\centering
\textbf{(b) Feature significance by cell types}\par\medskip
\begin{tabular*}{\linewidth}{@{\extracolsep{\fill}}lrr@{}}
\toprule
Cell types & DOGMA only & Integrated \\
\midrule
B     & 273 & 398 \\
CD4 T & 212 & 303 \\
CD8 T & 180 & 259 \\
DC    & 216 & 268 \\
Mono  & 121 & 290 \\
\bottomrule
\end{tabular*}
\end{minipage}
\end{table}

\begin{table}[h!]
\centering
\caption{Selected cell-type effects significant after integration but not with
DOGMA-seq alone (Bonferroni-adjusted $p<0.05$).  $P_{\mathrm{Bonf}}$ is the Bonferroni-adjusted $p$-value. }
\label{tab:sc-integrated-only}
\small
\setstretch{1}
\setlength{\tabcolsep}{3.5pt}
\renewcommand{\arraystretch}{1.15}
\begin{tabularx}{\linewidth}{@{}ll>{\RaggedRight\arraybackslash}Xrrrr@{}}
\toprule
 & & & \multicolumn{2}{c}{DOGMA only} & \multicolumn{2}{c}{Integrated} \\
\cmidrule(lr){4-5}\cmidrule(lr){6-7}
Cell type & Modality & Feature & Estimate (SE) & $P_{\mathrm{Bonf}}$ & Estimate (SE) & $P_{\mathrm{Bonf}}$ \\
\midrule
B     & ADT  & CD20 & 0.95 (0.46) & 1 & 1.64 (0.19) & $9.5\times10^{-15}$ \\  
CD4 T & ADT  & CD3 & 0.12 (0.16) & 1 & 1.09 (0.11) & $3.6\times10^{-18}$ \\
CD4 T & ADT  & CD158 (KIR) & $-0.78$ (0.33) & 1 & $-2.18$ (0.18) & $1.1\times10^{-31}$ \\
Mono  & RNA  & \textit{KLRD1} & $-1.93$ (0.54) & 1 & $-2.56$ (0.35) & $6.7\times10^{-10}$ \\
Mono  & ATAC & \textit{GATA3} locus & $-1.28$ (0.51) & 1 & $-1.77$ (0.34) & $5.4\times10^{-4}$ \\
\bottomrule
\end{tabularx}
\end{table}

\begin{figure}[htbp]
\centering
\includegraphics[width=0.9\linewidth]{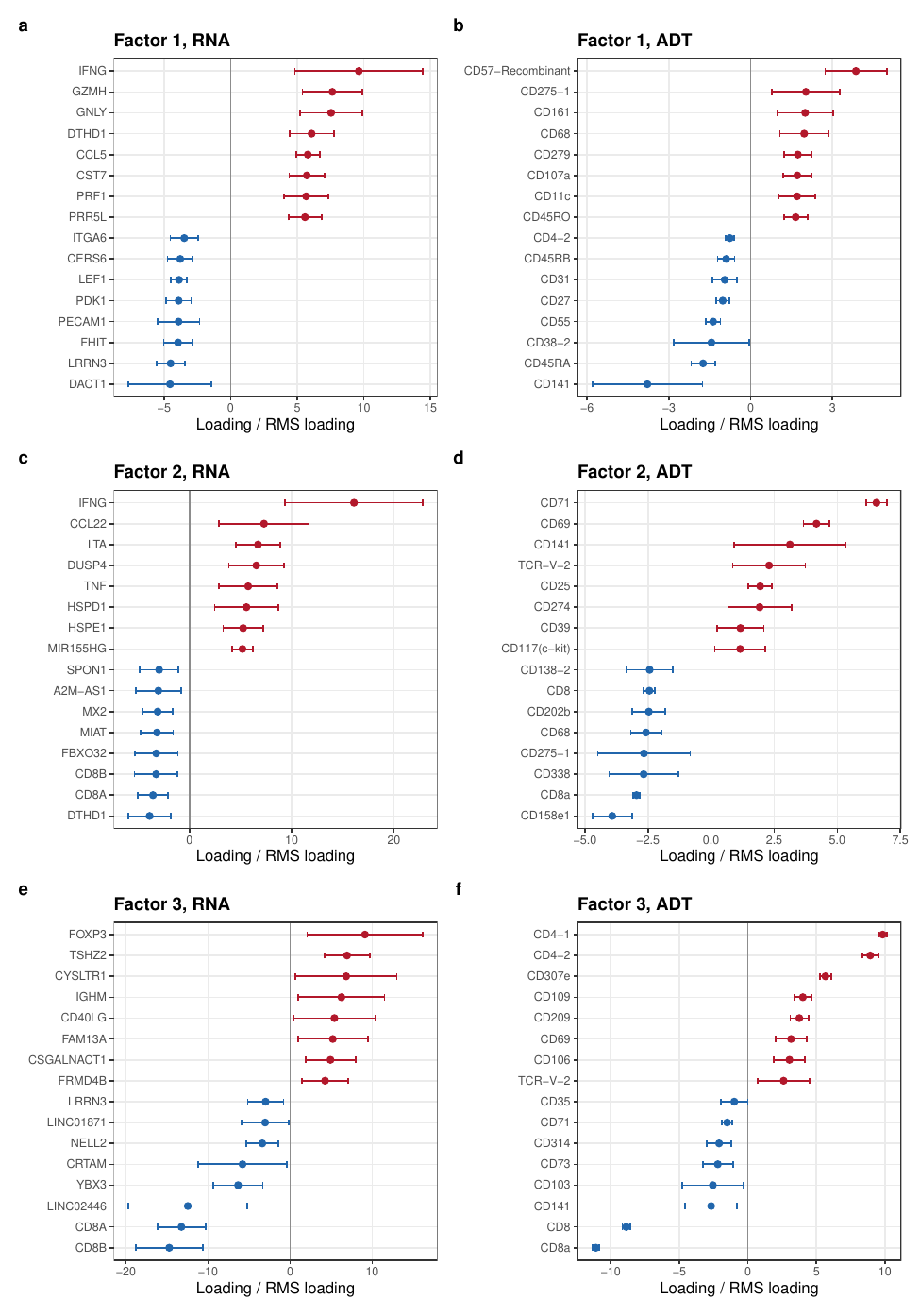}
\caption{Largest Bonferroni-significant loadings of
factors, scaled by the factor's root-mean-square
loading, with Bonferroni 95\% intervals.}
\label{fig:sc-factors}
\end{figure}

Table~\ref{tab:sc-factors} summarizes the number of significant loadings 
for each factor across the three modalities.
The first two factors are associated with a relatively large number 
of RNA and ADT features, whereas the third factor is associated 
with fewer features and has no significant loadings on ATAC peaks.
Furthermore, Figure~\ref{fig:sc-factors} presents selected significant RNA and ADT 
loadings for each factor.
The first factor has contrasting loadings on features associated with 
cytotoxic effector and naive T cells, implying that it may capture 
variation related to T-cell differentiation.
The second factor has positive loadings on activation-related features, 
such as \textit{IFNG} and CD69, suggesting that it captures T-cell activation.
For the third factor, the contrasting loadings on CD4- and CD8-associated 
features indicate that it captures variation distinguishing CD4 helper 
and regulatory T cells from CD8 T cells.
These loading patterns suggest that the proposed model captures 
biologically interpretable sources of molecular variation across 
modalities beyond those explained by the observed cell-type covariates.

\begin{table}[h!]
\centering
\caption{Number of features with statistically significant loadings 
after Bonferroni correction and suggested biological 
interpretation of each latent factor.}
\label{tab:sc-factors}
\small
\begin{tabular}{lcccc}
\toprule
Factor & RNA  & ADT   & ATAC  & Biological Interpretation \\
\midrule
1 & 425 & 121 & 51 & Cytotoxic effector/memory differentiation \\
2 & 261 & 115 & 12 & T-cell activation  \\
3 & 48 & 56 & 0 & CD4 versus CD8 T-cell differentiation \\
\bottomrule
\end{tabular}
\end{table}

\begin{figure}[H]
    \centering
    \includegraphics[width=0.9\linewidth]{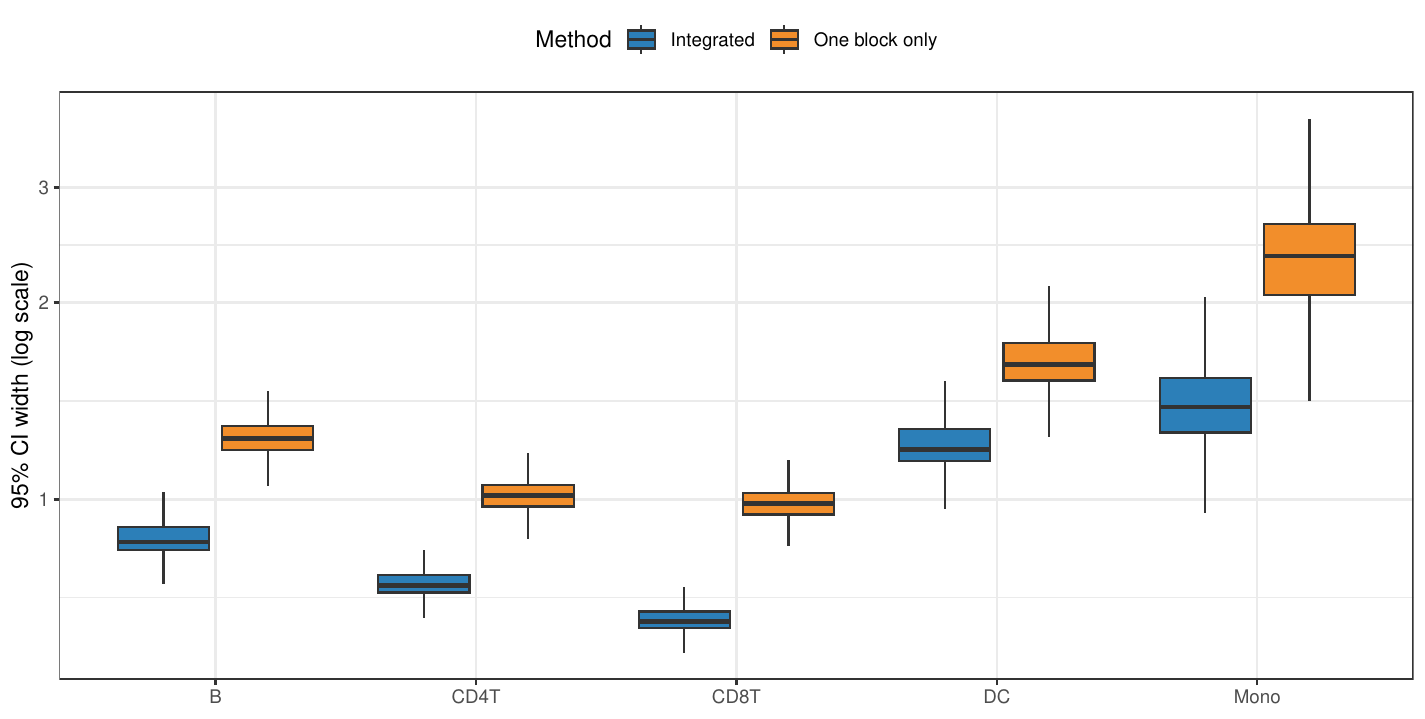}
    \caption{Comparison of Confidence Interval Width.  }
    \label{fig:ci width}
\end{figure}

Figure~\ref{fig:ci width} compares the confidence interval widths
of the estimated cell-type effects between the integrated
and DOGMA-only estimators.
The integrated estimator generally yields narrower confidence
intervals across all five cell types, indicating improved
estimation precision.
Together with the additional significant associations
identified in Tables~3 and 4, these results demonstrate
the practical benefits of integrating partially overlapping
multi-omics data for covariate-effect estimation and inference.

    

\section{Discussion}
\label{sec:discussion}

In this work, we investigate the integration of multi-source data under a covariate-adjusted generalized factor model. A central challenge
is that estimators obtained from different sources are subject to
source-specific transformations and therefore cannot be directly aggregated.
To address this issue, we develop an estimate-then-align method that first obtains the source-specific estimators and then uses shared items to align the factor loadings and subsequently covariate effects and latent factors.
We establish estimation consistency and asymptotic normality for the resulting integrated estimators, providing a theoretical foundation for statistical inference based on multi-source data with block-wise missingness.

Our procedure aligns sources in a fixed and prespecified order. Although the
underlying model does not depend on this order, the accuracy of sequential
alignment can depend on the number of the overlapping
items used at each step. A useful
future direction is to develop data-adaptive alignment strategies that use
the overlap structure to select the alignment order or combine information
from multiple alignment paths. For example, a graph-based procedure could
favor connections with larger and better-conditioned shared loading
matrices. Establishing theoretical guarantees for such adaptive procedures,
including the effect of reusing shared-item estimates across alignment
steps, is an interesting problem.

Another direction is to accommodate the heterogeneity that shared measurements may have
different loading and covariate-effect parameters across sources. 
A key challenge is to distinguish such heterogeneity from differences arising from source-specific rotations and shifts. One promising approach is to incorporate both shared and source-specific latent components into the model. Understanding how the extent and pattern of measurement overlap affect identifiability and statistical inference in such models remains an important open problem.

\setstretch{1.35}

\bibstyle{apalike}
\bibliography{reference}

\newpage

\end{document}